\documentclass[letterpaper]{article} % DO NOT CHANGE THIS
\usepackage{aaai2027}  % DO NOT CHANGE THIS
\usepackage[hyphens]{url}  % DO NOT CHANGE THIS
\usepackage{graphicx} % DO NOT CHANGE THIS
\def\UrlFont{\rm}  % DO NOT CHANGE THIS
\usepackage{natbib}  % DO NOT CHANGE THIS AND DO NOT ADD ANY OPTIONS TO IT
\usepackage{caption} % DO NOT CHANGE THIS AND DO NOT ADD ANY OPTIONS TO IT
\usepackage{algorithm}
\usepackage{algorithmic}

\usepackage{newfloat}
\usepackage{listings}
\DeclareCaptionStyle{ruled}{labelfont=normalfont,labelsep=colon,strut=off} % DO NOT CHANGE THIS
\floatstyle{ruled}
\newfloat{listing}{tb}{lst}{}
\floatname{listing}{Listing}

\usepackage{booktabs}

\usepackage{amsmath}
\usepackage{amssymb}
\usepackage[most]{tcolorbox}
\tcbuselibrary{skins, breakable}

\begin{document}

\title{Design Patent Prior-Art Retrieval \\
Grounded in Examiner Citations}

\author{
    Youjin Jung\textsuperscript{\rm 1}\equalcontrib,
    Noah Lee\textsuperscript{\rm 1}\equalcontrib,
    Hyun-seok Min\textsuperscript{\rm 2}\corresponding,
    Sungchul Choi\textsuperscript{\rm 1}\corresponding
}
\affiliations{
    \textsuperscript{\rm 1}Major in Industrial Data Science \& Engineering, Department of Industrial and Data Engineering,\\
    Pukyong National University, Busan, South Korea\\
    \textsuperscript{\rm 2}Tomocube Inc., Daejeon, South Korea\\
    \{wjd1dbwls, pizzalist\}@pukyong.ac.kr, hsmin@tomocube.com, sc82.choi@pknu.ac.kr
}
\maketitle

\begin{figure*}[t!]
  \centering
  \includegraphics[width=\linewidth]{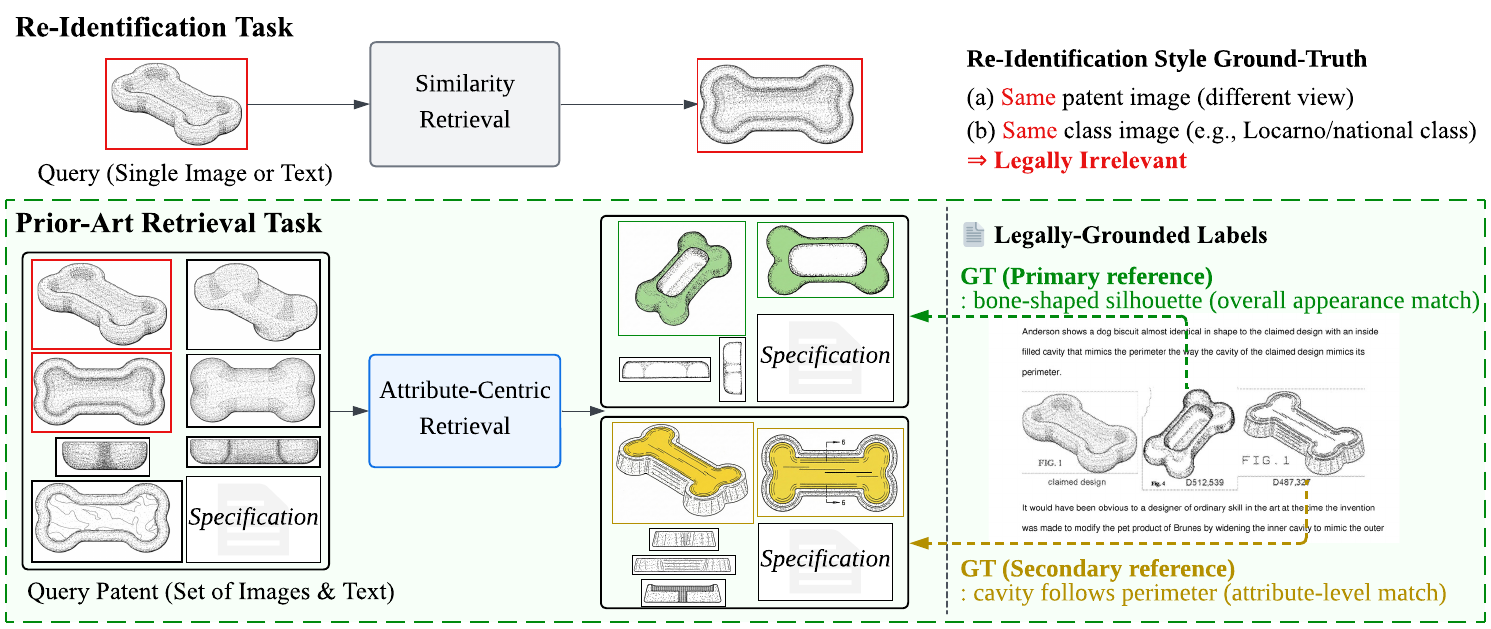}
  \caption{Overview of Design Patent Prior-Art Retrieval grounded in examiner citations, compared with existing Re-ID-style visual similarity retrieval.}
  \label{fig:intro_task_overview}
\end{figure*}

\begin{abstract}
In design patent practice, retrieving relevant prior art is critical yet labor-intensive, both for applicants assessing patentability before filing and for examiners searching for citable references.
Existing retrieval paradigms are predominantly framed as re-identification (Re-ID), supervised by different views of the \emph{same} patent and thus optimized for global visual similarity.
Prior-art relevance, however, is a finer-grained relationship between \emph{distinct} designs that share specific design features—one that global visual similarity alone cannot capture.
To bridge this gap, we formally define the task of \textbf{Design Patent Prior-Art Retrieval}, which aims to rank prior patents by their likelihood of being cited as prior art in examiner assessments of patentability.
To support this task, we introduce \textbf{Rejected Design patent pairs in Office Action (ReD-OA)}, the first benchmark that pairs design patents using examiner citations in Office Actions issued by the United States Patent and Trademark Office (USPTO).
Building on this benchmark, we evaluate a broad spectrum of retrieval approaches, spanning text-based, image-based, multimodal, and late-interaction retrievers, to characterize the difficulty of the task and establish strong reference points for future research.
As the strongest approach, we design \textbf{DALI} (Design-Attribute Late Interaction), a training-free retriever that represents each design patent with token-level embeddings in both modalities: CLIP text-token embeddings of LLM-extracted design attributes and CLIP image-patch embeddings of its drawings.
It scores candidates by fusing per-modality ColBERT-style MaxSim late interaction, enabling fine-grained, attribute-sensitive matching beyond global similarity.
DALI ranks first in both the $\S$102 and $\S$103 rejection scenarios, improving mAP@10 over the strongest baseline by $+8.73$ on $\S$102 (to 37.09) and $+5.65$ on $\S$103 (to 29.54).
Our analysis further shows that substantial headroom remains in examiner-citation prior-art retrieval, underscoring ReD-OA as a challenging and practically grounded benchmark.
\end{abstract}

\begin{links}
  % \link{Code}{https://...}      % TODO: final code URL
  \link{Datasets}{https://huggingface.co/datasets/red-oa/red-oa}
\end{links}

\section{Introduction}
Design patents protect the visual appearance of products, and searching for relevant prior art is a critical step both before filing and during examination~\cite{uspto_mpep1502}.
Applicants seek to proactively identify prior designs that may bar patentability, while examiners must efficiently retrieve relevant prior art when assessing novelty and non-obviousness~\cite{uspto_mpep1504}.
Such relevance is not settled by a design's overall visual impression alone. Examiners also compare individual design elements one by one, such as the shape or contour of specific parts, which demands fine-grained, attribute-level comparison.

Despite this practical need, most existing design patent retrieval studies~\cite{deeppatent,deeppatent2,higuchi2023patent,designclip} in effect treat the problem as re-identification (Re-ID)~\cite{ye2021deep}.
As illustrated in Figure~\ref{fig:intro_task_overview}, these approaches take a single drawing or a short textual description of one design as the query and retrieve the candidates most globally similar to it.
Relevance is defined solely by whether a retrieved item originates from the same patent as the query.

This paradigm is misaligned with examiner-citation relevance in two ways. First, examiners assess a design patent as a coherent whole, comprising multiple drawings and a specification, not a single drawing or a short description. Second, citation follows the examiner's stated rationale rather than overall visual similarity. A design with a closer overall impression is not necessarily cited, and two designs that differ substantially in appearance can still be cited together when they share one specific attribute. Global similarity to a single-item query addresses neither, leaving applicants and examiners to inspect many candidates by hand~\cite{vrochidis2010towards,zhu2011content}. Closing this gap requires supervision drawn from examiner citations and retrievers that compare whole patents at the attribute level.

Our contributions are summarized as follows:
\begin{itemize}
    \item \textbf{Design Patent Prior-Art Retrieval.}
    We formally define \textit{Design Patent Prior-Art Retrieval}: a complete design patent is the query, and prior patents are ranked by their likelihood of being cited by an examiner in a rejection of the query. The task surfaces likely-cited references for review and does not estimate rejection probability.
    
    \item \textbf{ReD-OA Benchmark.}
    We introduce ReD-OA (Rejected Design patent pairs in Office Action), the first benchmark that pairs rejected U.S.\ design patents with the prior designs explicitly cited by examiners in United States Patent and Trademark Office (USPTO) Office Actions. It covers both $\S$102 (novelty) and $\S$103 (non-obviousness) rejections, providing supervision signals that reflect professional examiner citation behavior.

    \item \textbf{Systematic Baselines and DALI.}
    We systematically benchmark text-based, image-based, multimodal, and late-interaction retrieval methods on ReD-OA. The strongest is DALI (Design-Attribute Late Interaction), a training-free retriever that fuses token-level late interaction over LLM-extracted design attributes and drawing patches, and it ranks first in both rejection scenarios.
\end{itemize}

\section{Related Work}
\label{sec:relatedwork}

\subsection{Design Patent Retrieval}
Patent retrieval over large-scale corpora is a long-standing problem in the patent domain~\cite{lupu2013patent,shalaby2019patent,shomee2025survey}, spanning document classification~\cite{lee2019patentbert,haghighian2022patentnet,jiang2020convolutional}, similar-patent retrieval~\cite{risch2020patentmatch,bekamiri2024patentsberta}, and prior-art search~\cite{golestan2015term,setchi2021artificial}.
Design patents, however, differ fundamentally from utility patents.
Their scope is defined primarily by drawings rather than detailed textual claims, which leaves them text-sparse.
As a result, both the retrieval input and the evaluation protocol depart from the text-centric setting of utility patents~\cite{mpep1503,deeppatent}.

Most design patent retrieval methods are accordingly built around drawings.
DeepPatent~\cite{deeppatent} provides large-scale design patent drawings with retrieval associations, enabling supervised metric learning for drawing-level retrieval.
To compensate for the text sparsity of design patents, IMPACT~\cite{impact} and a recent description-aware method~\cite{llminformed} augment drawings with LLM-generated descriptions; the latter further restricts evaluation to a time-filtered candidate pool that better approximates real examination conditions.
DesignCLIP~\cite{designclip} jointly addresses design patent classification and retrieval by combining generated descriptions with multi-view image learning.

Across this line of work, relevance is defined by proxy signals that scale easily: same-patent positives~\cite{deeppatent,deeppatent2,impact,designclip} or same-class grouping~\cite{llminformed,kavimandan2025hierarchical}.
Examiner-citation prior-art retrieval instead ranks distinct, whole patents by their likelihood of being cited by examiners, which demands patent-level, attribute-level comparison.
While such supervision so far exists only for utility patents~\citep[PANORAMA;][]{panorama}, ReD-OA brings it to design patents.

\subsection{Late-Interaction Retrieval}
\label{subsec:late-interaction}
Standard neural retrievers compress each query or document into a single global embedding and score a pair with one dot product, discarding token-level detail.
Late-interaction retrieval removes this bottleneck.
ColBERT~\cite{khattab2020colbert,santhanam2022colbertv2} keeps one contextualized embedding per text token and scores a pair by MaxSim late interaction: each query token is aligned to its most similar document token, and the resulting per-token maxima are summed.
This retains fine-grained correspondences that a single pooled vector blurs.
ColPali~\cite{faysse2025colpali} carries the same mechanism into the visual modality, encoding a document page as patch-level embeddings with a vision-language model and applying MaxSim between query tokens and image patches for visually rich document retrieval.

Our retriever, DALI, applies this late interaction jointly across both modalities for patent-level prior-art retrieval.
It provides the attribute-level comparison that examiner-citation relevance demands while remaining training-free, requiring no reranker, category labels, or LLM judge.

\section{ReD-OA benchmark}
\label{sec:building-the-red-oa-benchmark}

We operationalize the task with \textbf{ReD-OA}, a benchmark grounded in USPTO examination records.
Its ground truth is the set of U.S.\ design patents that examiners cite under 35~U.S.C.~$\S$102/$\S$103 in Non-Final Rejection (CTNF) documents.
Our code and benchmark are linked below the abstract.

\begin{figure}[t!]
  \centering
    \includegraphics[page=1,width=\linewidth]{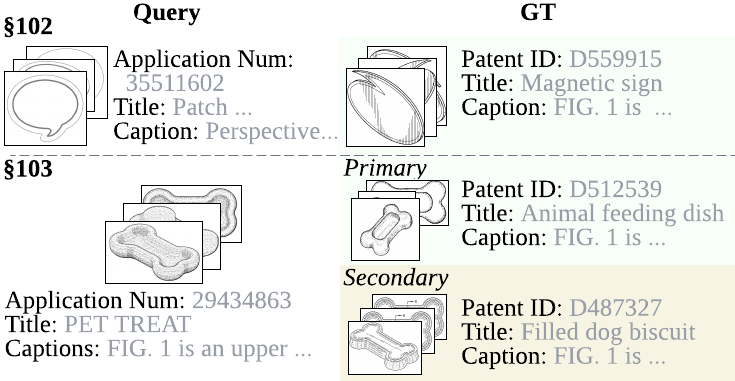}
    \caption{Examples of Query–GT pairs for $\S$102 and $\S$103 in ReD-OA. 
    For $\S$102, the GT is a reference the examiner treated as substantially the same as the rejected design.
    For $\S$103, the Primary is cited for overall impression similarity, while the Secondary is cited for similarity in a specific inner attribute (e.g., an inner filled cavity that mimics the outer perimeter).}
    \label{fig:data-overview}
\end{figure}

\subsection{Setting Rationale: $\S$102 and $\S$103}
\label{subsec:benchmark-rationale}
In USPTO design patent examination, prior-art-based rejections are typically issued under $\S$102 (novelty) or $\S$103 (non-obviousness), and the two grounds differ in how examiners present cited evidence~\cite{uspto_mpep1504}. Accordingly, we organize ReD-OA into these two rejection scenarios with different ground-truth structures.
$\S$102 rejections assume that the cited prior design anticipates the claimed design, which requires the two to be substantially the same in overall visual impression.
$\S$103 rejections typically start from a visually similar Primary reference and may rely on additional Secondary references to support modifications or incorporation of specific design attributes, so a citation can rest on a single shared attribute even when the two designs differ in overall appearance. We preserve these roles in our OA-grounded labeling (Figure~\ref{fig:intro_task_overview}), and ReD-OA therefore evaluates retrieval against both holistic similarity and attribute-level correspondence. Each Secondary reference is a positive independent of the Primary, so the benchmark measures first-stage retrieval of every cited reference. Figure~\ref{fig:data-overview} shows $\S$102/$\S$103 examples.

\subsection{Dataset Construction}
\label{subsec:dataset-construction}

\paragraph{OA-grounded Reference Extraction.}
We first compile 9,517 design patent applications with the Patent File Wrapper Search API~\cite{uspto_pfw_search_api}. For each, we collect rejection metadata (legal grounds, document types, and identifiers) from the Office Action Rejection API~\cite{uspto_oa_rejection_api} and the CTNF full text from the Office Action Text Retrieval API~\cite{uspto_oa_text_api}.
Since CTNF texts are not segmented by legal grounds, we link rejection type to its corresponding CTNF via document identifiers. 
Through this process and subsequent filters on U.S.\ design patent citations and usable drawings, we obtain $\S$102 and $\S$103 non-final rejection queries from applications dated August 2007 to October 2025 (stage-wise counts in App.~F).

The ground-truth labels are the citations explicitly listed by examiners in these CTNFs; we use the open-source LLM Qwen3-8B~\cite{yang2025qwen3} only to structure and normalize them.
For each case, the model returns (1) a legal-ground consistency check between the CTNF narrative and the rejection metadata, and (2) the extracted list of examiner-cited U.S.\ design patent identifiers.
Because Office Actions may cite heterogeneous references (e.g., utility patents, product evidence or non-patent literature), we retain only U.S. design patents to form design-to-design pairs.
For $\S$103, each cited design is also labeled as Primary or Secondary.

We re-annotated all 329 Office Actions against their original texts, checking cited IDs, legal grounds, Primary/Secondary roles, and heterogeneous references. All 490 released labels and their roles were confirmed. The five mismatches, all in $\S$103, were invalid IDs already removed by the pipeline (protocol and annotators in App.~F).
Finally, we canonicalize the extracted references, whose surface forms vary (e.g., ``D123,456'', ``U.S.\ Design Patent No.\ D...''), into a unified U.S.\ design patent ID with lightweight rule-based post-processing.

\paragraph{Drawings Data Construction.}
Raw drawing sheets often mix multiple views with non-drawing elements (e.g., margins or labels).
We therefore normalize every patent in ReD-OA into a set of individual drawing image--description pairs.
These pairs are sourced primarily from DeepPatent2~\cite{deeppatent2} and supplemented with USPTO-provided documents~\cite{uspto_pfw_documents_api,uspto_bulkdata_datasets} for patents outside its coverage.
Each query uses the drawings and specification of the application as filed (full pipeline and query year distribution in App.~A).

\begin{table}[t]
\centering
{\small
\setlength{\tabcolsep}{3pt}
\begin{tabular}{@{}lrrrrrr@{}}
\toprule
\textbf{Dataset} & \textbf{\#Q} & \textbf{\#Q img} & \textbf{\#T} & \textbf{\#T img} & \textbf{Pool} & \textbf{GT/Q}\\
\midrule                                                    
ReD-OA-102 & 100 & 723  & 121 & 774  & 8133 & 1.2\\
ReD-OA-103 & 229 & 1622 & 338 & 2137 & 8133 & 1.6\\
\bottomrule                                                 
\end{tabular}
}                                                           
\caption{ReD-OA statistics by type (\#Q/\#T: query/target patents; \#Q img/\#T img: their drawings; pool: sampled patents; GT/Q: mean GT per query).}
\label{tab:red-oa-stats}
\end{table}

\begin{figure}[t]
  \centering
    \includegraphics[page=1,width=0.9\linewidth]{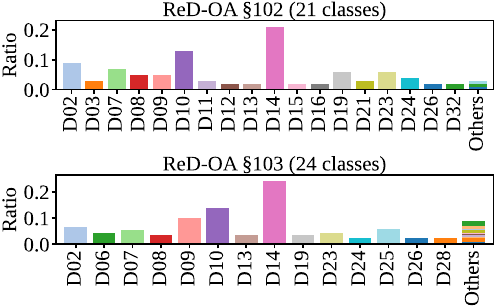}
    \caption{Design-class distribution of queries in ReD-OA, demonstrating diverse coverage of U.S. national design classes (21 classes in $\S$102; 24 classes in $\S$103).}
    \label{fig:query-class-dist}
  \end{figure}

\begin{figure}[t]
  \centering  \includegraphics[page=1,width=0.9\linewidth]{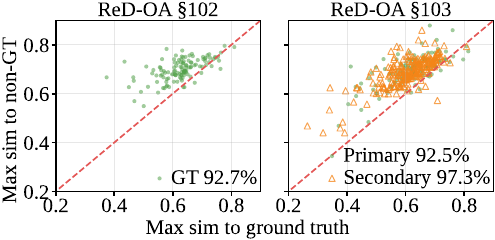}
  \caption{Scatter plot of maximum visual similarity to the ground truth (x-axis) versus the closest non-ground-truth candidate (y-axis), revealing frequent $y>x$ cases that challenge visual-only retrieval.
  }
  \label{fig:hard-negative}
\end{figure}

\subsection{Dataset Overview}
\label{subsec:data-overview}

Table~\ref{tab:red-oa-stats} summarizes ReD-OA statistics, where rejected patents are treated as \emph{queries} and examiner-cited design patents as \emph{targets}. 
The $\S$102 type contains 100 queries and 121 unique targets, with 1 to 5 ground-truth cited designs per query.
The $\S$103 type contains 229 queries and 338 unique targets, with 1 to 9 ground-truth cited designs per query, and some queries include only Primary or only Secondary references.
Figure~\ref{fig:query-class-dist} reports the query distribution by U.S. design class. For a controlled yet challenging setting, we evaluate each query on an expanded candidate pool. The pool combines all ground-truth targets with over 8,000 U.S. design patents sampled from DeepPatent2, with at most 20 patents drawn from each (grant year, Locarno top-level class) cell~\cite{locarno_wipo}.
This construction reduces category bias, making evaluation difficulty more consistent across design classes.

We also highlight the prevalence of hard negatives in ReD-OA.
As shown in Figure~\ref{fig:hard-negative}, many queries exhibit higher CLIP-based cosine similarity~\cite{radford2021learning} to non-ground-truth candidates than to the examiner-cited ground truth, demonstrating that our benchmark cannot be reliably solved by naive visual similarity alone.

\section{Retrieval Methods}
\label{sec:method}

\begin{figure*}[t]
  \centering
  \includegraphics[width=\linewidth]{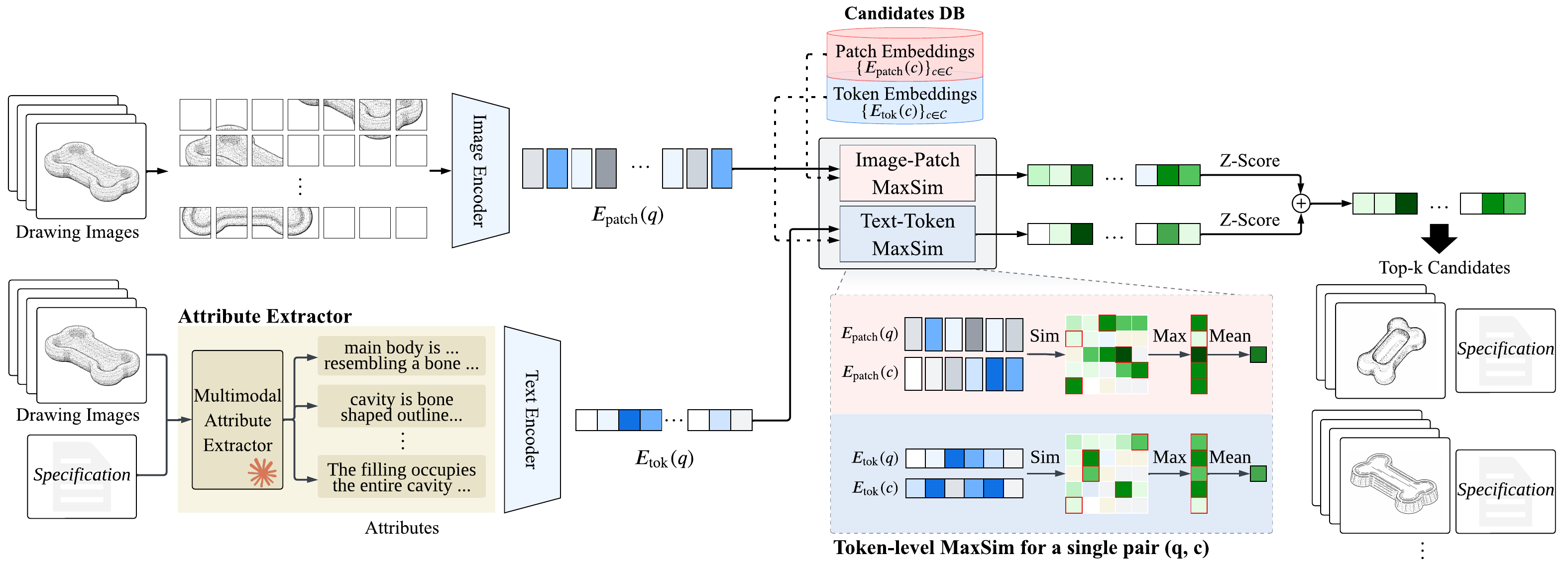}
  \caption{Overview of DALI (Design-Attribute Late Interaction). The drawings of a query patent $q$ are split into patches and encoded into image-patch embeddings $E_{\mathrm{patch}}(q)$, while a multimodal LLM extracts design-attribute texts from the drawings and the specification, which are encoded into text-token embeddings $E_{\mathrm{tok}}(q)$. Candidates are embedded by the same encoders, and the two channels are scored by token-level MaxSim, normalized by query-wise z-scores, and fused with equal weights. The inset shows the computation for a single pair $(q,c)$.}
  \label{fig:architecture}
\end{figure*}

Examiner-citation relevance demands fine-grained comparison of individual design features across both drawings and text, not a single global match. We design our retriever, DALI, around this demand, and ground it in a systematic study.

\subsection{Problem Formulation and Notation}
\label{subsec:problem-formulation}
\paragraph{Retrieval Task.}
Given a query design patent $q$, our goal is to rank a candidate pool
$C=\{c_1,\dots,c_N\}$ of prior patents by their likelihood of being cited as prior art in a rejection of $q$.
We apply time-aware filtering, masking any candidate published after the Office Action date of $q$ with $S(q,c)=-\infty$ (Section~\ref{sec:experiments-setup}).

\paragraph{Patent Representation.}
We represent each patent $P$ by two complementary forms of evidence: its drawing images
$I(P)=\{i_1,\dots,i_M\}$ and a set of \emph{design-attribute texts} $A(P)=\{a_1,\dots,a_L\}$.
The latter are short natural-language statements of visual design attributes
(e.g., ``rounded rectangular body'', ``raised central ridge'') generated from the drawings and the specification text by an LLM. From these, off-the-shelf CLIP encoders give four embedding maps shared by all methods: per-drawing image embeddings
$E_{\mathrm{img}}(P)$ and per-attribute text embeddings $E_{\mathrm{attr}}(P)$, together with their
finer-grained counterparts, image-patch embeddings $E_{\mathrm{patch}}(P)$ and text-token
embeddings $E_{\mathrm{tok}}(P)$.

\paragraph{Lower-Bound References.}
As lower bounds, we report two baselines that use no drawing or attribute content, each averaged
over 100 random trials. \emph{Uniform} scores the time-valid candidates at random. \emph{Same-class}
instead ranks candidates that share the query's U.S.\ design class above the rest in random order,
relying on class membership alone.

\subsection{Simple Baselines}
\label{subsec:simple-baselines}
Our simple baselines rank candidates by a cosine-similarity score computed
from these CLIP embeddings. We name each variant by its modality and its
aggregation order. The \emph{sim$\to$mean} order takes the cosine of every cross
pair between the unit embedding sets $X(q)$ and $X(c)$ and then averages them,
\[
S(q,c)=\frac{1}{|X(q)|\,|X(c)|}\sum_{i,j}\cos(x_i,x_j),
\]
where $x_i$ ranges over $X(q)$ and $x_j$ over $X(c)$. Applying this order to the
attribute embeddings ($X=E_{\mathrm{attr}}$), the drawing embeddings
($X=E_{\mathrm{img}}$), and their union ($X=E_{\mathrm{attr}}\cup E_{\mathrm{img}}$)
yields \emph{Text}, \emph{Image}, and \emph{Text+Img}, respectively. The \emph{mean$\to$sim} and \emph{max$\to$sim}
orders instead collapse each patent's drawing embeddings into one normalized vector,
by averaging or element-wise maximum, and score it with a single cosine.

\subsection{Late-Interaction Baselines}
\label{subsec:late-interaction-baselines}
The next group keeps unit-level embeddings and scores with MaxSim late
interaction, preserving the fine-grained correspondences that pooling discards.
Late interaction aligns each query unit to its best-matching candidate unit and
averages over the query, following ColBERT~\cite{khattab2020colbert},
\[
\mathrm{MaxSim}\big(X(q),X(c)\big)=\frac{1}{|X(q)|}\sum_i \max_j \cos(x_i,x_j).
\]
The four baselines differ only in modality (image or text) and matching granularity (whole units or
sub-units), so each cell of this design space is covered under a controlled
comparison.

\paragraph{Whole-unit MaxSim.} Treating each drawing or design-attribute text as a
single CLIP embedding gives the two whole-unit variants. \emph{Image-Level MaxSim}
aligns every query drawing to its best-matching candidate drawing,
$S(q,c)=\mathrm{MaxSim}\big(E_{\mathrm{img}}(q),E_{\mathrm{img}}(c)\big)$, and
\emph{Text-Level MaxSim} is its text counterpart over whole attribute texts,
$S(q,c)=\mathrm{MaxSim}\big(E_{\mathrm{attr}}(q),E_{\mathrm{attr}}(c)\big)$. Both keep
set-level matching across units but collapse the detail within each unit.

\paragraph{Sub-unit MaxSim.} Descending to sub-units preserves the finest detail in
each modality. \emph{Image-Patch MaxSim} flattens the CLIP image-patch tokens of all
drawings, $S_{\mathrm{patch}}(q,c)=\mathrm{MaxSim}\big(E_{\mathrm{patch}}(q),E_{\mathrm{patch}}(c)\big)$,
and \emph{Text-Token MaxSim} concatenates the CLIP text-token embeddings of all
design-attribute texts, $S_{\mathrm{tok}}(q,c)=\mathrm{MaxSim}\big(E_{\mathrm{tok}}(q),E_{\mathrm{tok}}(c)\big)$.

\subsection{DALI: Design-Attribute Late Interaction}
\label{subsec:dali}

DALI, our retriever, combines the two finest-granularity late-interaction
channels of Section~\ref{subsec:late-interaction-baselines}: it fuses Text-Token
MaxSim $S_{\mathrm{tok}}(q,c)$ over design-attribute tokens with Image-Patch
MaxSim $S_{\mathrm{patch}}(q,c)$ over drawing patches. Figure~\ref{fig:architecture} shows the full pipeline, from attribute extraction
to the fused score.

This design follows from how examiner citations arise. Such citations often rest
on a shared attribute rather than global resemblance: two designs may be cited
together because they agree on one specific feature. DALI therefore compares patents at the
level of individual attributes in both modalities, rather than through a single
global vector.
Because the channels lie on different scales, we place them on a common scale
with query-wise z-score normalization,
\[
\tilde{S}(q,c)=\frac{S(q,c)-\mu_q(S)}{\sigma_q(S)},
\]
where $\mu_q(S)$ and $\sigma_q(S)$ are the mean and standard deviation of $S(q,\cdot)$
over the time-valid candidates of $q$, and combine them with equal weight (near-optimal among tested weights, App.~H),
\[
S_{\mathrm{DALI}}(q,c)=\tilde{S}_{\mathrm{tok}}(q,c)+\tilde{S}_{\mathrm{patch}}(q,c).
\]
Fusing them lets text and image evidence complement each other.
Since $\mu_q$ and $\sigma_q$ span all time-valid candidates, DALI must score every candidate, making per-query cost linear in pool size and normalized scores pool-dependent.

\section{Experiments}
\subsection{Experimental Setup}
\label{sec:experiments-setup}
\paragraph{Datasets.}
We evaluate all methods on ReD-OA. Time-aware filtering keeps only candidates available at examination, i.e., published on or before the query's Office Action date.
For $\S$103, we report Primary, Secondary, and Overall results, where Overall treats all ground-truth references as relevant.

\paragraph{Baselines.} We compare the full spectrum of retrieval methods defined in Section~\ref{sec:method}.

\paragraph{Evaluation Metrics.}
We report Mean Average Precision (mAP), which suits ReD-OA because a query may correspond to multiple relevant prior-art patents: it jointly captures the coverage and ranking quality of all relevant documents~\cite{manning2008introduction,deeppatent,baldrati2023zero}. We evaluate at ranks 10 and 50 but report mAP@10 in the main tables for space; mAP@50 yields the same conclusions (App.~D).

\paragraph{Implementation Details.}
All visual and textual representations are encoded using LAION-2B~\cite{NEURIPS2022_a1859deb} pretrained CLIP models provided through OpenCLIP~\cite{cherti2023reproducible}. We report results for two vision transformer backbones, ViT-L/14~\cite{dosovitskiy2020image} and ViT-g/14~\cite{zhai2022scaling}, and use ViT-L/14 by default unless otherwise specified. Token embeddings are final-layer outputs after each encoder's output projection. Text tokens exclude padding but keep the start and end tokens. Image tokens are the patch tokens of up to ten drawings per patent, excluding the class token (App.~B). Design-attribute texts are extracted with Claude Sonnet~4.6 by default, and alternative extractors are compared in our extractor ablation.

\paragraph{Computation and Cost.}
CLIP encoding runs on a single NVIDIA RTX 3090 GPU. Indexing ReD-OA with our default extractor cost \$302.96 with the batch API at the time of experimentation (per-split costs in App.~L). Once attributes are stored, all subsequent retrieval runs without additional LLM calls.
On this GPU, a DALI query over the full pool takes 1.2--1.5\,s on average, and the index takes 4.6\,MB (ViT-L/14) or 6.1\,MB (ViT-g/14) per patent (App.~K).

\begin{table}[t]
\centering
{\small
\setlength{\tabcolsep}{2pt}
\begin{tabular}{@{}l c ccc@{}}
\toprule
& \textbf{\S102} & \multicolumn{3}{c}{\textbf{\S103}} \\
\cmidrule(lr){2-2}\cmidrule(lr){3-5}
\textbf{Method} & Overall & Overall & Primary & Secondary \\
\midrule
Random (uniform)    & 0.04 & 0.05 & 0.06 & 0.05 \\
Random (same-class) & 0.41 & 0.33 & 0.41 & 0.28 \\
\midrule
\multicolumn{5}{@{}l}{\textit{ViT-L/14}} \\
Text (sim$\to$mean)     & 10.88 &  7.92 &  7.23 &  8.48 \\
Image (sim$\to$mean)    & 10.75 &  7.21 & 10.95 &  5.28 \\
Image (mean$\to$sim)    & 18.06 & 13.06 & 16.49 & 10.94 \\
Image (max$\to$sim)     & 13.16 & 10.78 & 15.71 &  7.93 \\
Text+Img (sim$\to$mean) & 10.69 &  7.64 &  9.55 &  6.75 \\
\addlinespace[2pt]
Text-Level MaxSim  & 18.88 & 16.08 & 18.85 & 14.34 \\
Image-Level MaxSim & 20.99 & 15.54 & 20.23 & 12.92 \\
Text-Token MaxSim  & 20.92 & 17.97 & 20.25 & 16.59 \\
Image-Patch MaxSim & \underline{24.44} & \underline{21.17} &
                     \underline{26.25} & \underline{16.76} \\
\textbf{DALI (Ours)} & \textbf{32.22} & \textbf{28.83} &
                       \textbf{31.02} & \textbf{24.53} \\
\midrule
\multicolumn{5}{@{}l}{\textit{ViT-g/14}} \\
Text (sim$\to$mean)     & 15.23 &  8.55 &  8.58 &  8.66 \\
Image (sim$\to$mean)    & 13.49 &  9.72 & 13.41 &  7.66 \\
Image (mean$\to$sim)    & 17.44 & 13.18 & 17.95 & 10.22 \\
Image (max$\to$sim)     & 14.04 & 10.66 & 15.10 &  7.90 \\
Text+Img (sim$\to$mean) & 13.56 &  9.57 & 10.61 &  8.51 \\
\addlinespace[2pt]
Text-Level MaxSim  & 22.40 & 17.71 & 18.82 & 16.51 \\
Image-Level MaxSim & 21.86 & 17.58 & 22.39 & 13.45 \\
Text-Token MaxSim  & 22.16 & 18.16 & 20.09 & 16.97 \\
Image-Patch MaxSim & \underline{28.36} & \underline{23.89} &
                     \underline{29.96} & \underline{18.67} \\
\textbf{DALI (Ours)} & \textbf{37.09} & \textbf{29.54} &
                       \textbf{33.01} & \textbf{25.40} \\
\bottomrule
\end{tabular}
}
\caption{Prior-art retrieval results on ReD-OA (mAP@10, \%).
\textbf{Bold} marks the best result and \underline{underline} the
strongest baseline per column.}
\label{tab:red-oa-main}
\end{table}

\subsection{Prior-Art Retrieval on ReD-OA}
Table~\ref{tab:red-oa-main} reports our quantitative results on ReD-OA. DALI ranks first in every column---$\S$102 Overall, $\S$103 Overall, and $\S$103 Primary and Secondary---under both backbones. Against the strongest baseline, Image-Patch MaxSim, it improves mAP@10 on $\S$102 by $+8.73$ (to 37.09) for ViT-g/14 and $+7.78$ (to 32.22) for ViT-L/14, and on $\S$103 Overall by $+5.65$ (to 29.54) and $+7.66$ (to 28.83), respectively. These gains are statistically significant across all four settings (paired permutation test, all $p<0.01$; App.~E).

This ranking reflects how each family aggregates evidence.
Simple baselines aggregate similarity uniformly, discarding the selective unit-to-unit alignment of MaxSim and diluting the attribute-level correspondences on which relevance depends.
Late-interaction methods keep this alignment and rank consistently higher; even the strongest simple baseline, Image (mean$\to$sim), stays below every late-interaction method and trails the strongest, Image-Patch MaxSim, by a wide margin. This is consistent with the hard negatives in ReD-OA (Figure~\ref{fig:hard-negative}), where global similarity alone cannot resolve relevance.

DALI's advantage comes from fusing the two finest late-interaction channels. Text-Token MaxSim (over attribute tokens) and Image-Patch MaxSim (over drawing patches) each capture fine-grained correspondences within a single modality, but neither suffices alone. 
Their complementarity is visible in the scores: DALI surpasses both component channels by a large margin, lifting their 22.16 (Text-Token) and 28.36 (Image-Patch) to 37.09 on $\S$102 with ViT-g/14. The gain holds under both backbones, with the best absolute performance reached by the stronger ViT-g/14.

Further experiments test where this gain comes from and how far it extends: fusion controls with DALI's normalization (App.~H), alternative candidate pools and pool sizes (App.~I), patent-domain encoders from DesignCLIP~\cite{designclip} and IMPACT~\cite{impact} (App.~G), and Recall@10/50 (App.~D). DALI keeps its lead in nearly all of these settings.

\label{subsec:ablation}
\subsection{Ablation Studies}
\begin{table}[t]
\centering
{\small
\setlength{\tabcolsep}{2pt}
\begin{tabular}{@{}l c ccc@{}}
\toprule
& \textbf{\S102} & \multicolumn{3}{c}{\textbf{\S103}} \\
\cmidrule(lr){2-2}\cmidrule(lr){3-5}
\textbf{Text form} & Overall & Overall & Primary & Secondary \\
\midrule
\multicolumn{5}{@{}l}{\textit{ViT-L/14}} \\
Holistic description & 29.68 & 27.78 & \textbf{31.33} & 23.56 \\
\textbf{Design attributes (Ours)} & \textbf{32.22} & \textbf{28.83} &
                          31.02 & \textbf{24.53} \\
\midrule
\multicolumn{5}{@{}l}{\textit{ViT-g/14}} \\
Holistic description & 33.59 & 28.61 & 32.37 & 24.18 \\
\textbf{Design attributes (Ours)} & \textbf{37.09} & \textbf{29.54} &
                          \textbf{33.01} & \textbf{25.40} \\
\bottomrule
\end{tabular}
}
\caption{Effect of design-attribute decomposition (mAP@10, \%). Only the generated text form differs, comparing a single holistic description (IMPACT prompt) with our decomposed design attributes. The extractor, scoring, and image branch are fixed.}
\label{tab:text-ablation}
\end{table}
\paragraph{Effect of Design-Attribute Decomposition.}
Table~\ref{tab:text-ablation} is a controlled study showing that our text-extraction scheme, which decomposes a patent into per-attribute sentences, outperforms single-caption extraction. As the comparison, we apply a single holistic description using the caption-extraction prompt proposed by IMPACT~\cite{impact} within the same pipeline so that only the text form changes. Our decomposition improves mAP@10 by up to $+3.50$ and reaches 37.09 on $\S$102 with ViT-g/14.

Both $\S$102 and $\S$103 Primary involve references of similar overall appearance, yet they demand different degrees of discrimination. Under $\S$102, a single reference negates novelty only when it is substantially the same as the claimed design. Confirming such sameness demands the finest discrimination. A $\S$103 Primary reference, by contrast, is only a visually similar starting point for a combination rejection and need not be identical. The finer text from decomposition therefore yields its largest gain on $\S$102. 
On $\S$103 Primary, which is relatively insensitive to this text precision, the effect is essentially neutral (ViT-L/14 $-0.31$, ViT-g/14 $+0.64$).

Most importantly, on $\S$103 Secondary---where attribute-level comparison is decisive---decomposition yields consistent gains under both backbones (ViT-L/14 23.56$\to$24.53, ViT-g/14 24.18$\to$25.40). This directly supports our premise that text expressed at the attribute level better captures attribute-grounded references.

\begin{table}[t]
\centering
{\small
\begin{tabular}{@{}l cc cc@{}}
\toprule
& \multicolumn{2}{c}{\textbf{\S102}} & \multicolumn{2}{c}{\textbf{\S103}} \\
\cmidrule(lr){2-3}\cmidrule(lr){4-5}
\textbf{Attribute extractor} & DALI & $\Delta$ & DALI & $\Delta$ \\
\midrule
\multicolumn{5}{@{}l}{\textit{ViT-L/14}\quad\small(w/o design attributes: 24.44 / 21.17)} \\
\quad + Qwen3.5-35B-A3B & 24.01 & $-0.43$ & 23.92 & $+2.75$ \\
\quad + Gemini 2.5 Pro & 27.79 & $+3.35$ & 24.94 & $+3.77$ \\
\quad + GPT-4.1 & 31.66 & $+7.22$ & 26.94 & $+5.77$ \\
\quad + Claude Sonnet 4.6 & \textbf{32.22} & $+7.78$ & \textbf{28.83} & $+7.66$ \\
\midrule
\multicolumn{5}{@{}l}{\textit{ViT-g/14}\quad\small(w/o design attributes: 28.36 / 23.89)} \\
\quad + Qwen3.5-35B-A3B & 28.68 & $+0.32$ & 27.27 & $+3.38$ \\
\quad + Gemini 2.5 Pro & 32.97 & $+4.61$ & 27.00 & $+3.11$ \\
\quad + GPT-4.1 & 36.46 & $+8.10$ & \textbf{30.33} & $+6.44$ \\
\quad + Claude Sonnet 4.6 & \textbf{37.09} & $+8.73$ & 29.54 & $+5.65$ \\
\bottomrule
\end{tabular}
}
\caption{Attribute-extractor ablation on ReD-OA, reported as Overall mAP@10. $\Delta$ is the gain over the same pipeline without design attributes, i.e., Image-Patch MaxSim in Table~\ref{tab:red-oa-main}, whose per-backbone scores are in parentheses.}
\label{tab:extractor-ablation}
\end{table}

\paragraph{Attribute Extractor.}
Table~\ref{tab:extractor-ablation} varies the attribute extractor and measures DALI's gain (Overall mAP@10; $\Delta$ is the gain over Image-Patch MaxSim, the strongest image-only baseline). The two legal grounds respond differently to extractor quality. Under $\S$103 (non-obviousness), attribute text only needs to surface a shared attribute that the image branch misses, so every extractor---including the open-source Qwen~\cite{qwen35}---yields clear gains (Qwen $+2.75$/$+3.38$). Under $\S$102 (novelty), where near-identical candidates must be separated, more precise text is more effective: capable extractors from Gemini to Claude all deliver solid gains, and only the weakest open model is at break-even on this hardest setting. Gains thus grow with extractor quality, most steeply on $\S$102, yet the $\S$103 gains are already secured with an open model, showing that DALI is not tied to a specific or proprietary LLM.

\begin{figure}[t!]
  \centering
  \includegraphics[page=1,width=\linewidth]{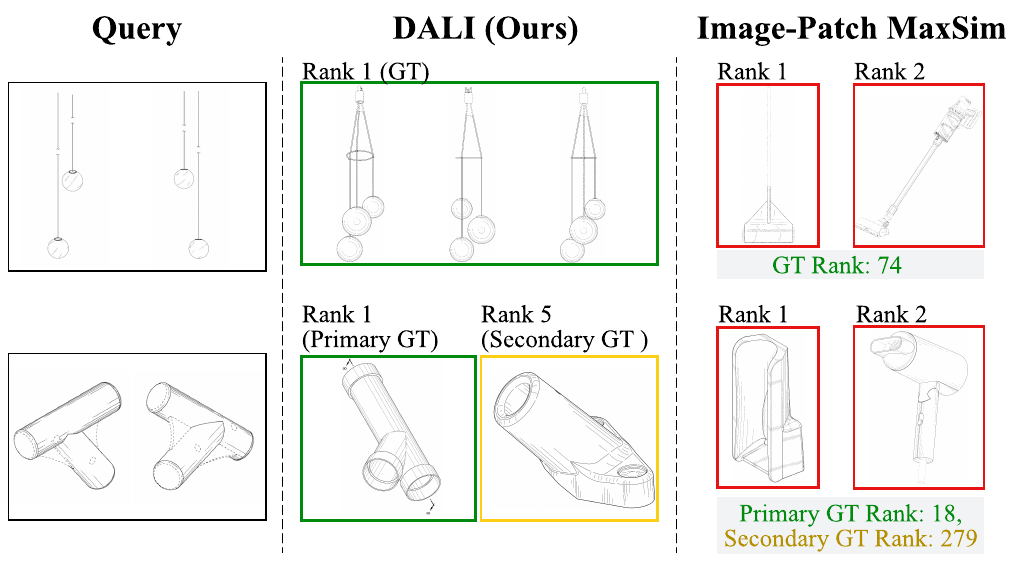}
  \caption{Qualitative comparison of DALI vs.\ Image-Patch MaxSim on ReD-OA. Two query cases are shown (top: $\S$102; bottom: $\S$103), with top-ranked retrievals and rank positions.}
  \label{fig:qualitative_analysis}
\end{figure}

\subsection{Qualitative Results}
\label{subsec:qualitative}
Figure~\ref{fig:qualitative_analysis} compares DALI with Image-Patch MaxSim, the strongest baseline, on two cases.
For the $\S$102 ceiling-light query (top), the baseline promotes a snow pusher and a stick vacuum, unrelated designs that resemble the query only in their vertical-bar silhouette. The baseline ranks the ground truth 74th, while DALI ranks it first.
The $\S$103 pipe-fitting case (bottom) shows the same failure at the level of examiner rationale. The baseline reaches the Primary and Secondary references only at rank 18 and rank 279, while DALI reaches them at rank 1 and rank 5. The Secondary reference, a bicycle stem, differs entirely from the query in overall appearance, so global visual similarity cannot reach it. The Office Action cites this reference for one reason: it teaches \emph{``the difference in the shape at the ends of the pipe.''}
DALI instead compares designs attribute by attribute, and among its aligned pairs it recovers ``open end enclosed by a ring,'' the exact feature the examiner relied on.

\section{Conclusion and Future Work}
We introduce Design Patent Prior-Art Retrieval, a task that ranks prior design patents by their likelihood of being cited to reject a query patent.
To support this task, we construct ReD-OA, the first design patent benchmark grounded in USPTO Office Actions. 
On ReD-OA, we systematically benchmark text-based, image-based, multimodal, and late-interaction retrieval methods, establishing DALI as the strongest reference point.
It improves mAP@10 over the strongest baseline by +8.73 on $\S$102 and +5.65 on $\S$103.

Even with these gains, all evaluated methods leave many examiner-cited references outside the top ranks, and every late-interaction method scores lowest on $\S$103 Secondary references. Reaching such references requires reasoning about how two designs would be combined, and a natural next step is to retrieve Secondary references conditioned on the Primary. ReD-OA's labels are verified examiner citations rather than an exhaustive enumeration of relevant prior art, so some uncited candidates may also be relevant. We release 1,906 uncited query--candidate pairs flagged by an LLM judge as candidates for expert review (App.~J). Future work can extend our benchmark beyond U.S.\ design patents and train retrievers directly on examiner citations. ReD-OA and DALI provide a strong, reproducible starting point for these directions.

% \section*{Acknowledgments}
% 사사 문구 기입 예정

\bibliography{aaai2027}

\twocolumn[{\centering\LARGE\bfseries Appendix\par\vspace{1.5em}}]
% Appendix: defining this macro makes arXiv_supplementary.tex skip its own preamble
\def\isChecklistMainFile{}
\makeatletter
\@ifundefined{isChecklistMainFile}{
  \newif\ifsuppStandalone
  \suppStandalonetrue
}{
  \newif\ifsuppStandalone
  \suppStandalonefalse
}
\makeatother

\ifsuppStandalone
\documentclass[letterpaper]{article}
\usepackage[submission]{aaai2027}
\usepackage[hyphens]{url}
\usepackage{graphicx}
\urlstyle{rm}
\def\UrlFont{\rm}
\usepackage{natbib}
\usepackage{caption}
\usepackage{booktabs}
\usepackage{amsmath}
\usepackage{amssymb}

\usepackage[most]{tcolorbox}
\tcbuselibrary{skins, breakable}

\renewcommand{\topfraction}{0.95}
\renewcommand{\textfraction}{0.05}
\renewcommand{\floatpagefraction}{0.8}
\renewcommand{\thefigure}{S\arabic{figure}}
\renewcommand{\thetable}{S\arabic{table}}

\frenchspacing
\setcounter{secnumdepth}{2}
\pdfinfo{
/TemplateVersion (2027.1)
}
\begin{document}
\title{Supplementary Material \\
Design Patent Prior-Art Retrieval \\
Grounded in Examiner Citations}
\author{Anonymous Submission}
\affiliations{Anonymous Institution}
\maketitle
\fi

\appendix

\section{Drawing Collection and Normalization}
\label{app:drawing-pipeline}
Every patent in ReD-OA is normalized into a set of individual drawing image--description pairs. Wherever DeepPatent2 covers a patent, we reuse its per-view segmented crops directly. The remaining patents go through the fallback pipeline described below. Most of them are query applications, which are recent enough to fall outside DeepPatent2's coverage, together with a
portion of the cited references.

\paragraph{Source documents.}
For query applications we download the official drawing documents (DRW) via the USPTO Patent File Wrapper Documents API. For cited references, which are granted patents, we obtain the drawing pages and the grant-XML specification from USPTO bulk data products. All sources are public USPTO material.

\paragraph{Page splitting and view cropping.}
Raw drawing documents are multi-page PDFs, and a single page usually holds several figure views together with non-drawing elements such as margins, sheet headers, and reference labels. We rasterize each PDF page by page and crop every view into its own image using per-figure bounding boxes. The resulting crops follow the same segmented format DeepPatent2 uses, so patents from either source can be mixed downstream without further processing.

\paragraph{Figure captions.}
Design patent specifications enumerate captions of the form ``FIG.~1 is a front view of\,\ldots''. Where the grant XML is available we read the caption block from it directly. For image-only documents we recover the text with DeepSeek-OCR,\footnote{\url{https://huggingface.co/deepseek-ai/DeepSeek-OCR}} prompted to transcribe each drawing page to markdown. GPT-4.1 then maps each transcribed caption sentence to its figure number, giving one caption record per patent.

\paragraph{Dates and identifiers.}
For every query we record the date of the Office Action that carries the rejection, and for every candidate its publication date. These dates are what the time-aware filtering uses: a candidate is valid for a query if it was published on or before that Office Action date. The cutoff is an availability filter, not a legal test of prior-art status, and it excludes no examiner-cited reference. All identifiers are canonicalized to USPTO application numbers for queries and design patent numbers for candidates.

\paragraph{Query material.}
Each query uses the drawings and specification of the application as filed, and nothing from after the rejection.

\begin{figure}[t]
\centering
\includegraphics[width=\linewidth]{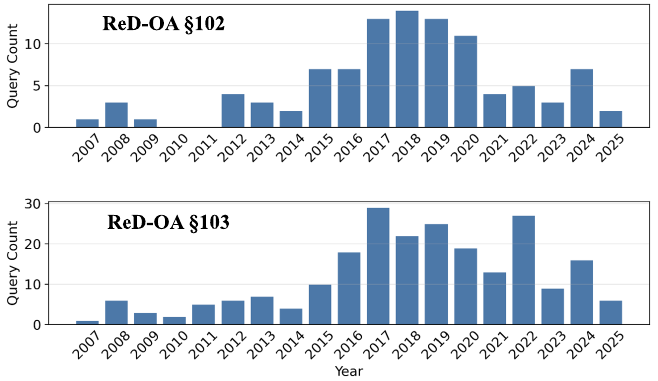}
\caption{Distribution of rejection years of the ReD-OA queries.}
\label{fig:oa-year-dist}
\end{figure}

\paragraph{Rejection years.}
The Office Actions of the final queries span 2007--2025, with a median year of 2018 for \S102 and 2019 for \S103. Of the 100 \S102 queries, 67 were rejected in 2016--2022, as were 154 of the 229 \S103 queries (Figure~\ref{fig:oa-year-dist}).

\paragraph{Per-patent drawing cap.}
All encoders and extractors consume at most ten crops per patent; the released benchmark pins each patent directory to exactly the ten crops used in the reported runs. Drawing order does not affect any score, as every aggregation over views is order-invariant.

\begin{figure*}[p]
\centering
\includegraphics[width=0.8\linewidth]{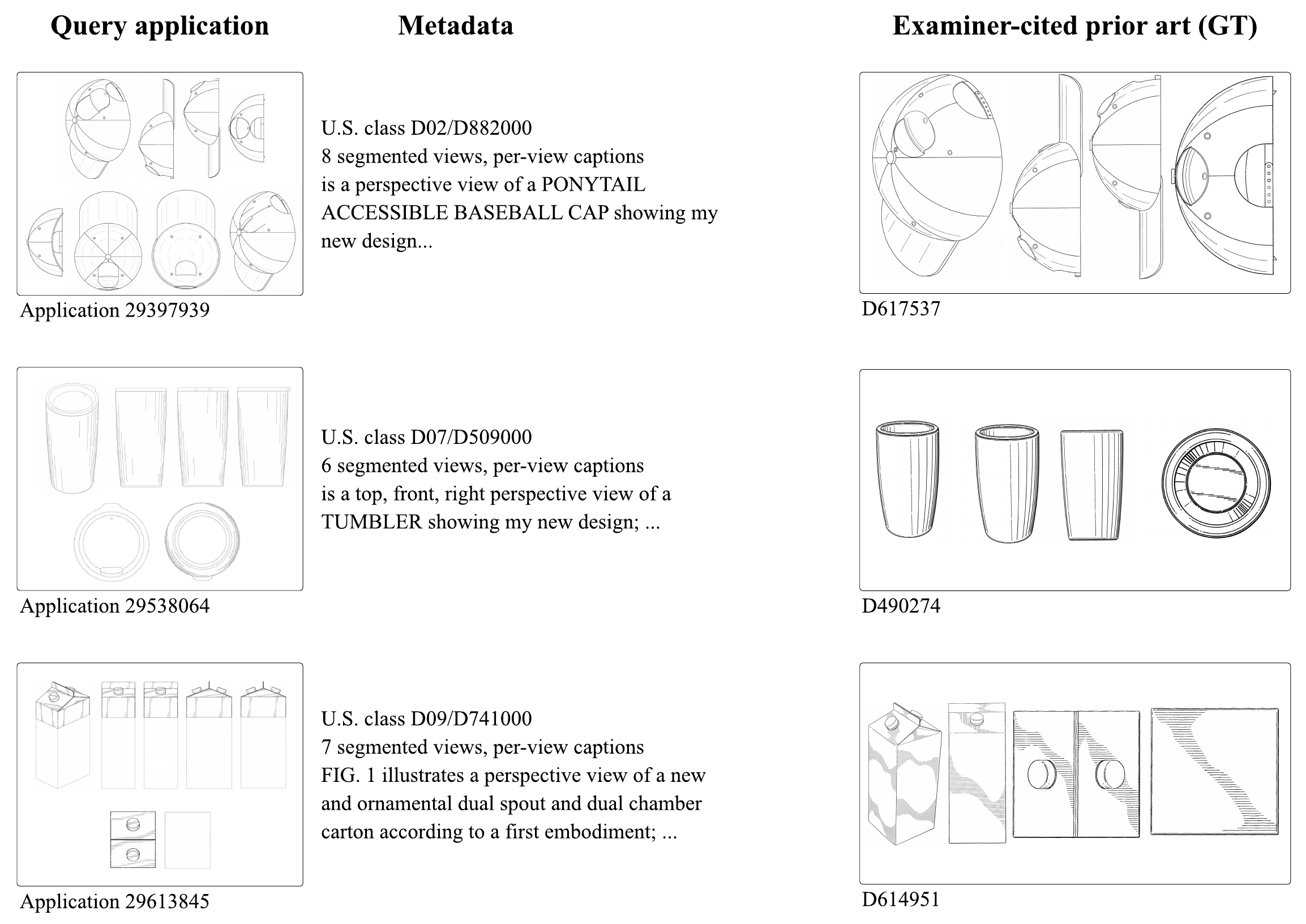}
\caption{ReD-OA-102 examples. Each row shows a query application (segmented
views), its metadata (U.S. design class, view count, one figure caption), and
the examiner-cited reference.}
\label{fig:dataset-examples-102}
\end{figure*}

\begin{figure*}[p]
\centering
\includegraphics[width=0.8\linewidth]{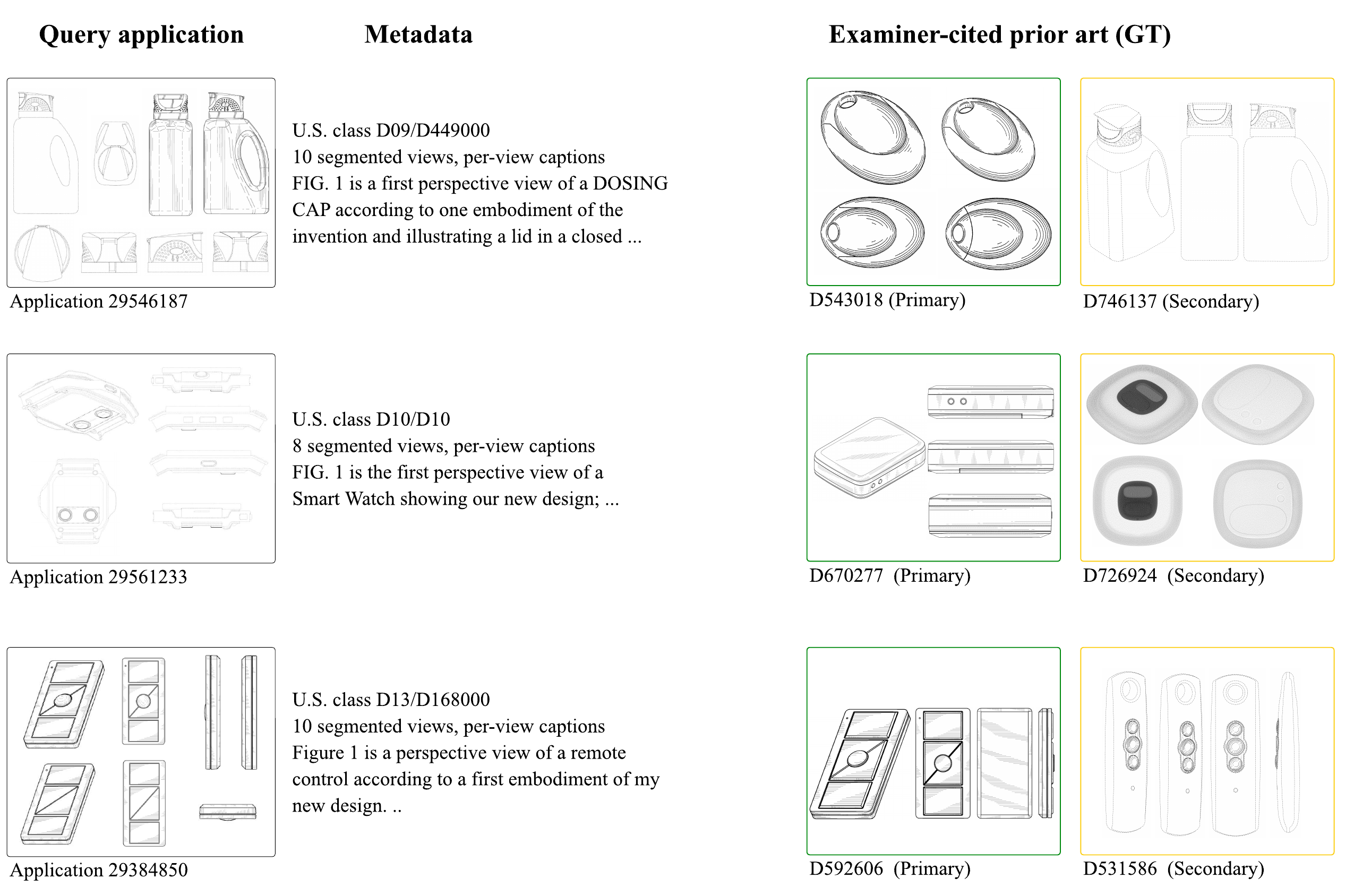}
\caption{ReD-OA-103 examples, same layout. Primary references in green,
Secondary in orange.}
\label{fig:dataset-examples-103}
\end{figure*}

\paragraph{Examples.}
Figures~\ref{fig:dataset-examples-102} and~\ref{fig:dataset-examples-103}
show three queries per split with their drawings, metadata, and examiner-cited references. Cited references carry the same form of metadata; the figures
show only their drawings.

\section{Attribute Extraction}
\label{app:prompts}

\subsection{Design-Attribute Extraction Prompt}
\label{app:prompt-attributes}
Figure~\ref{fig:prompt-attributes} gives the prompt sent to every attribute extractor.\footnote{The phrase ``infringement similarity assessment'' in the prompt only instructs the model to describe objective visual attributes. The task evaluated in this paper is examiner-citation retrieval.}

\begin{figure*}[p]
\centering
\begin{tcolorbox}[
  colback=yellow!5,
  colframe=yellow!40!black,
  title=LLM Prompt Template for the Design-Attribute Extractor,
  fonttitle=\bfseries,
  boxrule=0.6pt,
  left=6pt, right=6pt, top=5pt, bottom=5pt
]
\small
You are an expert patent examiner specialized in design patent analysis.
Your task is to produce a precise, exhaustive, and objective description of
the design shown in the provided patent drawings and text.
The goal is to support infringement similarity assessment -- therefore, avoid
vague or creative language and focus on concrete visual and structural details.
Use consistent terminology across similar parts and avoid redundant expressions.
Do not speculate beyond what is visible or described.

\medskip
\textbf{\#\# Input} \\
Patent Drawings: Up to 10 images of design patent drawings \\
Design Patent Description Text: The official textual description accompanying
the design drawings

\medskip
\textbf{\#\# Output} \\
Generate a JSON object describing the design in a attribute-based,
hierarchical manner, following the guidelines below.

\medskip
\textbf{\#\# Guidelines} \\
1. Identify the design's category or classification \\
- Determine the general class (e.g., ``smartphone,'' ``chair,'' ``bottle,''
``vehicle exterior'') from both text and images. \\
- Use standardized, neutral terminology (avoid brand or subjective words).

2. Decompose the design into its key attributes \\
- Break down the object into major parts (e.g., ``body,'' ``handle,''
``display panel,'' ``cap,'' ``leg,'' ``base''). \\
- For each attribute, merge all details into a single sentence, including
shape, proportion/position, surface texture, and notable features.

3. Avoid ambiguous or aesthetic adjectives \\
Prefer factual terms like ``flat,'' ``concave,'' ``cylindrical,''
``symmetrical,'' instead of ``beautiful,'' ``elegant,'' etc.

4. Be comprehensive but concise \\
- Capture all visible attributes and relationships necessary for infringement
comparison. \\
- Omit irrelevant background elements or perspective-specific details.

5. Output format (JSON) \\
Use the exact JSON structure below. \texttt{attributes} MUST be a single-level
JSON object mapping attribute names to one-sentence string descriptions.
Nested objects, arrays, or key-value attribute lists are strictly prohibited.

\medskip
{\ttfamily
\{ \\
\hspace*{2em}"category": ..., \\
\hspace*{2em}"attributes": \{\} \\
\}
}
\end{tcolorbox}
\caption{The prompt sent to every attribute extractor reported in the main text, together with up to ten drawing crops and the patent's caption text.}
\label{fig:prompt-attributes}
\end{figure*}

\subsection{A Complete Extraction Example}
\label{app:extraction-example}

Figure~\ref{fig:extraction-example} shows one real record from the released attributes. Each attribute string is tokenized and encoded separately by the CLIP text encoder, and the token embeddings of all attributes of a patent form its text-token set. DALI matches this set against the text-token set of a candidate with MaxSim. Drawing patches form a separate channel, and the two channel scores are z-scored per query and summed, as described in the main text.

\begin{figure*}[p]
\centering
\begin{tcolorbox}[
  colback=yellow!5,
  colframe=yellow!40!black,
  title=Extractor Output for Query Application 29207480 (ReD-OA-102),
  fonttitle=\bfseries,
  boxrule=0.6pt,
  left=6pt, right=6pt, top=5pt, bottom=5pt
]
\small
\textbf{category:} mesh basket (portion of surface design)

\medskip
\textbf{attributes:}

\smallskip
\texttt{overall\_form:} Rectangular panel form with slightly wider horizontal
dimension than vertical, representing a portion of a mesh basket surface as
claimed in the design.

\smallskip
\texttt{front\_surface\_texture:} Uniform, continuous diamond/rhombus-shaped
mesh pattern covering the entire front face, with small repeating openings
arranged in a consistent diagonal grid across the full surface area.

\smallskip
\texttt{rear\_surface\_texture:} Substantially identical to the front view,
featuring the same uniform diamond/rhombus-shaped mesh pattern across the
entire rear face.

\smallskip
\texttt{top\_surface:} Approximately square in plan view with uniformly rounded
corners, covered entirely by the same continuous diamond/rhombus-shaped mesh pattern with no interruptions or additional features.
\end{tcolorbox}
\caption{One real record from the released attributes, produced by Claude Sonnet 4.6 (4 of 11 attributes shown).}
\label{fig:extraction-example}
\end{figure*}

\subsection{Token Extraction}
\label{app:token-extraction}

\paragraph{Text tokens.}
Each attribute string is tokenized on its own. We take the output of the last layer of the CLIP text transformer, apply the final layer normalization and the text projection, and L2-normalize each token embedding. Every non-padding position is kept, including the start-of-text and end-of-text tokens, and the tokens of all attribute strings of a patent are concatenated into its text-token set.

\paragraph{Image patches.}
For each drawing crop we take the output of the last vision transformer block, apply the final layer normalization and the visual projection, and L2-normalize each patch embedding. Only patch tokens are used; the class token is excluded. A patent contributes the patches of at most ten crops, 256 patches per crop for the two /14 backbones.

\section{Evaluation Metric}
\label{app:metrics}

\begin{table*}[t]
\centering
{\small
\setlength{\tabcolsep}{5pt}
\begin{tabular}{@{}l c ccc@{}}
\toprule
& \textbf{\S102} & \multicolumn{3}{c}{\textbf{\S103}} \\
\cmidrule(lr){2-2}\cmidrule(lr){3-5}
\textbf{Method} & Overall & Overall & Primary & Secondary \\
\midrule
Random (uniform)    & 0.04 / 0.07 & 0.05 / 0.08 & 0.06 / 0.09 & 0.05 / 0.08 \\
Random (same-class) & 0.41 / 0.58 & 0.33 / 0.50 & 0.41 / 0.62 & 0.28 / 0.42 \\
\midrule
\multicolumn{5}{@{}l}{\textit{ViT-L/14}} \\
Text (sim$\to$mean)     & 10.88 / 11.66 &  7.92 /  8.93 &  7.23 /  8.15 &  8.48 /  9.48 \\
Image (sim$\to$mean)    & 10.75 / 11.30 &  7.21 /  7.82 & 10.95 / 11.43 &  5.28 /  5.90 \\
Image (mean$\to$sim)    & 18.06 / 18.55 & 13.06 / 13.74 & 16.49 / 16.93 & 10.94 / 11.62 \\
Image (max$\to$sim)     & 13.16 / 13.82 & 10.78 / 11.56 & 15.71 / 16.24 &  7.93 /  8.80 \\
Text+Img (sim$\to$mean) & 10.69 / 11.59 &  7.64 /  8.69 &  9.55 / 10.32 &  6.75 /  7.94 \\
\addlinespace[2pt]
Text-Level MaxSim  & 18.88 / 20.06 & 16.08 / 17.34 & 18.85 / 19.48 & 14.34 / 15.77 \\
Image-Level MaxSim & 20.99 / 22.03 & 15.54 / 16.59 & 20.23 / 21.07 & 12.92 / 13.90 \\
Text-Token MaxSim  & 20.92 / 21.79 & 17.97 / 19.03 & 20.25 / 20.91 & 16.59 / \underline{17.65} \\
Image-Patch MaxSim & \underline{24.44} / \underline{25.15}
                   & \underline{21.17} / \underline{21.98}
                   & \underline{26.25} / \underline{26.97}
                   & \underline{16.76} / 17.38 \\
\textbf{DALI (Ours)} & \textbf{32.22} / \textbf{33.01}
                     & \textbf{28.83} / \textbf{29.90}
                     & \textbf{31.02} / \textbf{31.83}
                     & \textbf{24.53} / \textbf{25.54} \\
\midrule
\multicolumn{5}{@{}l}{\textit{ViT-g/14}} \\
Text (sim$\to$mean)     & 15.23 / 16.24 &  8.55 /  9.97 &  8.58 /  9.91 &  8.66 /  9.91 \\
Image (sim$\to$mean)    & 13.49 / 14.02 &  9.72 / 10.39 & 13.41 / 13.92 &  7.66 /  8.35 \\
Image (mean$\to$sim)    & 17.44 / 17.94 & 13.18 / 13.84 & 17.95 / 18.41 & 10.22 / 10.83 \\
Image (max$\to$sim)     & 14.04 / 14.55 & 10.66 / 11.40 & 15.10 / 15.53 &  7.90 /  8.79 \\
Text+Img (sim$\to$mean) & 13.56 / 14.35 &  9.57 / 10.92 & 10.61 / 11.71 &  8.51 /  9.84 \\
\addlinespace[2pt]
Text-Level MaxSim  & 22.40 / 23.13 & 17.71 / 18.84 & 18.82 / 19.74 & 16.51 / 17.55 \\
Image-Level MaxSim & 21.86 / 22.47 & 17.58 / 18.28 & 22.39 / 22.97 & 13.45 / 14.12 \\
Text-Token MaxSim  & 22.16 / 22.86 & 18.16 / 19.16 & 20.09 / 20.72 & 16.97 / 17.98 \\
Image-Patch MaxSim & \underline{28.36} / \underline{29.23}
                   & \underline{23.89} / \underline{24.79}
                   & \underline{29.96} / \underline{30.65}
                   & \underline{18.67} / \underline{19.44} \\
\textbf{DALI (Ours)} & \textbf{37.09} / \textbf{37.50}
                     & \textbf{29.54} / \textbf{30.50}
                     & \textbf{33.01} / \textbf{33.82}
                     & \textbf{25.40} / \textbf{26.26} \\
\bottomrule
\end{tabular}
}
\caption{Prior-art retrieval results on ReD-OA at both cutoffs
(mAP@10 / mAP@50, \%). The mAP@10 values match the main text; mAP@50 is computed from the same score matrices. \textbf{Bold} marks the best result and \underline{underline} the strongest baseline per column. The Random rows use no embeddings and are backbone-independent.}
\label{tab:supp-main}
\end{table*}

\paragraph{Ranked list.}
For a query $q$ we score every candidate in the pool $C$ and sort by score in
descending order. Time-aware filtering assigns $s(q,c)=-\infty$ to any
candidate published after the Office Action date of $q$, so time-invalid
candidates occupy the tail of the list and cannot contribute to any cutoff we
report. A candidate published on that date is treated as valid. Let $c_r$ denote the candidate
at rank $r$.

\paragraph{Relevance set.}
The relevance set $R(q)$ is the set of examiner-cited design patents that
survive the same time filter. For ReD-OA-102 it is the set of cited
references. For ReD-OA-103 it depends on the reported setting:
\[
R_{\mathrm{Prim}}(q)=P(q),\qquad R_{\mathrm{Sec}}(q)=S(q),
\]
\[
R_{\mathrm{Over}}(q)=P(q)\cup S(q),
\]
where $P(q)$ and $S(q)$ are the Primary and Secondary references cited for
$q$.

\paragraph{AP and mAP.}
With $\mathbf{1}[\cdot]$ the indicator function, precision at rank $r$ and
average precision at cutoff $k$ are
\[
P@r(q)=\frac{1}{r}\sum_{j=1}^{r}\mathbf{1}\!\left[c_j\in R(q)\right],
\]
\[
\mathrm{AP}@k(q)=\frac{1}{\min\!\left(|R(q)|,\,k\right)}
\sum_{r=1}^{k}\mathbf{1}\!\left[c_r\in R(q)\right]\cdot P@r(q).
\]
We normalize by $\min\!\left(|R(q)|,k\right)$ rather than by $|R(q)|$. A
query whose relevant references outnumber the cutoff can therefore still
attain $\mathrm{AP}@k(q)=1$, so the metric is not capped below 1 by
$|R(q)|>k$. Reproducing our reported values requires this normalization.
Finally, we average over the queries that have at least one relevant
reference under the setting being reported,
\[
\mathrm{mAP}@k=\frac{1}{|Q_{\mathrm{eval}}|}\sum_{q\in Q_{\mathrm{eval}}}
\mathrm{AP}@k(q),
\]
where $Q_{\mathrm{eval}}=\{q:R(q)\neq\emptyset\}$. This exclusion is material
for ReD-OA-103, where some queries carry only Primary or only Secondary
references. Such a query contributes to the Overall column and to the column
matching the role it carries, but not to the other role's column. We report
$k\in\{10,50\}$ and scale all values to percentages.

\paragraph{Recall.}
Recall at cutoff $k$ is the fraction of the relevance set retrieved within
the top $k$,
\[
\mathrm{Recall}@k(q)=\frac{1}{|R(q)|}
\sum_{r=1}^{k}\mathbf{1}\!\left[c_r\in R(q)\right],
\]
averaged over the same query set $Q_{\mathrm{eval}}$ and under the same role
rule as mAP. Unlike $\mathrm{AP}@k$, it is normalized by $|R(q)|$.

\section{Full Results}
\label{app:full-results}

The main text reports mAP@10; Table~\ref{tab:supp-main} repeats every cell of the main results table and adds the mAP@50 companion computed from the same score matrices. mAP@50 changes no conclusion: DALI remains first in every column, and every late-interaction method remains above every simple baseline. Image-Patch MaxSim remains the strongest baseline in every column except \S103 Secondary with ViT-L/14, where Text-Token MaxSim is 0.3 points higher.

Table~\ref{tab:supp-recall} reports Recall@10 and Recall@50 in the same eight cells. DALI has the highest Recall@10 in every cell. Across the cells it retrieves 35--52\% of the cited references within the top 10, against 29--42\% for Image-Patch MaxSim and about 0.2\% for a random ranking. At Recall@50 it is the highest in seven cells; on \S103 Secondary with ViT-L/14, Text-Level MaxSim is 0.2 points higher.

\begin{table*}[t]
\centering
{\small
\setlength{\tabcolsep}{5pt}
\begin{tabular}{@{}l c ccc@{}}
\toprule
& \textbf{\S102} & \multicolumn{3}{c}{\textbf{\S103}} \\
\cmidrule(lr){2-2}\cmidrule(lr){3-5}
\textbf{Method} & Overall & Overall & Primary & Secondary \\
\midrule
Random (expected)       &  0.21 /  1.04 &  0.19 /  0.96 &  0.20 /  1.00 &  0.19 /  0.95 \\
\midrule
\multicolumn{5}{@{}l}{\textit{ViT-L/14}} \\
Text (sim$\to$mean)     & 17.50 / 35.17 & 19.80 / 36.45 & 18.36 / 35.51 & 21.98 / 39.17 \\
Image (sim$\to$mean)    & 18.50 / 31.33 & 12.69 / 25.50 & 18.12 / 28.26 &  9.85 / 24.33 \\
Image (mean$\to$sim)    & 24.67 / 35.40 & 20.15 / 32.43 & 23.07 / 32.73 & 19.94 / 32.98 \\
Image (max$\to$sim)     & 19.53 / 32.15 & 19.06 / 33.17 & 21.74 / 34.42 & 18.95 / 34.55 \\
Text+Img (sim$\to$mean) & 20.50 / 40.42 & 20.41 / 39.77 & 23.67 / 39.49 & 17.79 / 41.77 \\
\addlinespace[2pt]
Text-Level MaxSim       & 31.32 / 52.00 & 28.80 / 47.90 & 30.43 / 43.84 & 29.46 / \textbf{51.97} \\
Image-Level MaxSim      & 26.28 / 43.48 & 24.72 / 41.45 & 27.17 / 43.96 & 23.93 / 39.15 \\
Text-Token MaxSim       & 36.42 / 50.55 & 29.55 / 46.16 & 29.47 / 43.12 & 31.25 / 49.39 \\
Image-Patch MaxSim      & 30.07 / 43.68 & 31.41 / 46.03 & 35.75 / 50.60 & 28.81 / 41.07 \\
\textbf{DALI (Ours)}    & \textbf{46.02} / \textbf{59.50} & \textbf{38.49} / \textbf{54.72} & \textbf{42.51} / \textbf{58.70} & \textbf{35.04} / 51.79 \\
\midrule
\multicolumn{5}{@{}l}{\textit{ViT-g/14}} \\
Text (sim$\to$mean)     & 21.25 / 41.73 & 20.84 / 45.38 & 17.27 / 44.20 & 24.72 / 48.71 \\
Image (sim$\to$mean)    & 21.03 / 32.53 & 15.72 / 27.47 & 19.57 / 28.62 & 14.24 / 29.16 \\
Image (mean$\to$sim)    & 25.48 / 36.35 & 21.90 / 33.60 & 24.64 / 32.85 & 21.13 / 33.45 \\
Image (max$\to$sim)     & 20.50 / 31.05 & 16.35 / 29.70 & 22.10 / 31.52 & 14.87 / 31.35 \\
Text+Img (sim$\to$mean) & 28.70 / 45.10 & 21.59 / 43.16 & 21.50 / 41.67 & 21.96 / 47.40 \\
\addlinespace[2pt]
Text-Level MaxSim       & 40.68 / 54.10 & 29.64 / 50.05 & 26.21 / 47.83 & 33.95 / 52.65 \\
Image-Level MaxSim      & 32.18 / 43.30 & 31.72 / 43.18 & 35.02 / 47.34 & 30.14 / 41.20 \\
Text-Token MaxSim       & 39.42 / 50.25 & 29.11 / 44.06 & 27.29 / 40.70 & 32.46 / 48.43 \\
Image-Patch MaxSim      & 37.35 / 51.63 & 36.61 / 49.99 & 41.91 / 53.74 & 33.98 / 47.33 \\
\textbf{DALI (Ours)}    & \textbf{51.85} / \textbf{57.83} & \textbf{41.38} / \textbf{57.85} & \textbf{43.60} / \textbf{60.87} & \textbf{40.04} / \textbf{55.33} \\
\bottomrule
\end{tabular}
}
\caption{Recall@10 / Recall@50 (\%) on ReD-OA. \textbf{Bold} marks the best result per column and cutoff. The Random row is the expected recall of a uniformly random ranking over the time-valid candidates.}
\label{tab:supp-recall}
\end{table*}

\section{Statistical Significance}
\label{app:significance}

For each of the four main settings (statute $\times$ backbone) we compare DALI against the strongest baseline,
Image-Patch MaxSim, on \emph{paired} per-query AP: both methods are evaluated on the identical query set, candidate pool, and time mask, so each query contributes one difference $d_q = \mathrm{AP}(\text{DALI}) -
\mathrm{AP}(\text{baseline})$.

Table~\ref{tab:supp-significance} reports (i) a two-sided sign-flip permutation test on the mean of $d_q$ with 20{,}000 resamples, (ii) a paired-bootstrap 95\% confidence interval on $\Delta$mAP with 20{,}000 resamples, and (iii) win/tie/loss counts over queries. Resampling uses a generator seeded with 42. With 20{,}000 resamples the smallest attainable $p$ is $1/20001 \approx 5\times10^{-5}$; the four
\S103 cells sit at that floor.

Ties are frequent, and they are dominated by queries on which \emph{neither} method retrieves a cited reference within the cutoff. At AP@10, 50 of the 67 ties on \S102 and 111 of the 148 ties on \S103 (ViT-L/14) have $\mathrm{AP}=0$ under both methods, against 16 and 25 with $\mathrm{AP}=1$ under both. Ties therefore measure how hard the benchmark is rather than agreement on easy queries, which makes the win/loss counts a conservative summary of the gap.

\begin{table}[t]
\centering
{\small
\setlength{\tabcolsep}{3.5pt}
\begin{tabular}{@{}l r r@{\,}l r@{}}
\toprule
\textbf{Setting} & \textbf{W/T/L} & $\Delta$\textbf{mAP} &
\textbf{[95\% CI]} & $p$ \\
\midrule
\multicolumn{5}{@{}l}{\textit{per-query AP@10}} \\
\S102, ViT-L/14 & 27/67/6   & $+7.78$ & $[+3.01,+12.68]$ & $0.0017$ \\
\S102, ViT-g/14 & 28/67/5   & $+8.73$ & $[+4.21,+13.63]$ & $0.0002$ \\
\S103, ViT-L/14 & 60/148/21 & $+7.67$ & $[+4.15,+11.28]$ & $5\times10^{-5}$ \\
\S103, ViT-g/14 & 53/149/27 & $+5.65$ & $[+2.93,+8.51]$  & $5\times10^{-5}$ \\
\midrule
\multicolumn{5}{@{}l}{\textit{per-query AP@50}} \\
\S102, ViT-L/14 & 39/53/8   & $+7.86$ & $[+3.22,+12.63]$ & $0.0013$ \\
\S102, ViT-g/14 & 32/60/8   & $+8.27$ & $[+3.97,+13.01]$ & $0.0003$ \\
\S103, ViT-L/14 & 85/105/39 & $+7.91$ & $[+4.49,+11.44]$ & $5\times10^{-5}$ \\
\S103, ViT-g/14 & 75/114/40 & $+5.72$ & $[+3.11,+8.50]$  & $5\times10^{-5}$ \\
\bottomrule
\end{tabular}
}
\caption{DALI vs.\ Image-Patch MaxSim, paired over queries (Overall relevance; $n{=}100$ for \S102, $n{=}229$ for \S103). W/T/L counts queries DALI wins, ties, and loses. $\Delta$mAP is computed from unrounded per-query values and can differ by 0.01 from the difference of the rounded means reported elsewhere.}
\label{tab:supp-significance}
\end{table}

Across all eight cells---both statutes, both backbones, both cutoffs---the
improvement is significant at $p<0.01$ and the confidence interval excludes
zero. The gain is not driven by a few outlier queries: DALI wins 1.9--5.6
times as many queries as it loses in every cell.

The additional experiments in Appendices~\ref{app:encoders}--\ref{app:pool}
use the same paired tests (two-sided sign-flip permutation test and paired
bootstrap, 20{,}000 resamples each, seed 42) and report them in place.

\section{Dataset Selection, Statistics, and Label Audit}
\label{app:dataset}

\paragraph{Construction funnel.}
Table~\ref{tab:supp-funnel} reports how many applications remain at each stage of the construction. We start from 9,517 design applications. Of these, 1,015 carry a \S102 rejection and 858 a \S103 rejection (300 carry both), and 958 and 827 have an Office Action text that could be retrieved and linked to the rejection. After citation extraction, 176 and 358 applications cite at least one U.S. design patent, and drawings are available for 135 and 269 of them. The final benchmark keeps the 100 and 229 queries for which both the query and its cited references have segmented drawings. The benchmark size thus reflects how many rejections cite a U.S. design patent with usable drawings, not a sampling choice.

\begin{table}[t]
\centering
{\small
\setlength{\tabcolsep}{5pt}
\begin{tabular}{@{}l rr@{}}
\toprule
\textbf{Stage} & \textbf{\S102} & \textbf{\S103} \\
\midrule
Design applications collected & \multicolumn{2}{c}{9,517 (shared)} \\
With a \S102 / \S103 rejection & 1,015 & 858 \\
With Office Action text        & 958   & 827 \\
Citing a U.S. design patent    & 176   & 358 \\
With drawings                  & 135   & 269 \\
With segmented drawings (final) & \textbf{100} & \textbf{229} \\
\bottomrule
\end{tabular}
}
\caption{Number of applications remaining at each stage of ReD-OA construction.}
\label{tab:supp-funnel}
\end{table}

\paragraph{Re-annotation of all Office Actions.}
Two authors re-annotated all 329 Office Actions of the final benchmark. The review covered the patent identifiers, the \S102/\S103 type, the Primary/Secondary roles, and the handling of heterogeneous references such as utility patents, product evidence, and non-patent literature. All 490 released labels were confirmed. The only 5 mismatches, all in \S103, were invalid identifiers that the post-processing step of the pipeline had already removed.

\section{Comparison with Patent-Domain Encoders}
\label{app:encoders}

DesignCLIP~\cite{designclip} and PatentCLIP, the CLIP model fine-tuned on the IMPACT dataset~\cite{impact}, are trained on design patent data, but neither is trained on examiner citations, and both release only ViT-B/32 encoders.\footnote{We use the checkpoints linked from the official repositories: \url{https://huggingface.co/hhshomee2/PatentCLIP_Vit_B} for DesignCLIP and \url{https://huggingface.co/ellen625/PatentCLIP_ViT_B} for PatentCLIP.} We therefore run the two encoders and the general LAION CLIP ViT-B/32~\cite{NEURIPS2022_a1859deb,cherti2023reproducible} in the same ReD-OA pipeline. For each encoder, Table~\ref{tab:supp-encoders} reports Image (mean$\to$sim), which is closest to how the two retrievers are originally used, Image-Patch MaxSim, the strongest baseline of the main text, Text-Token MaxSim, and DALI.

\begin{table}[t]
\centering
{\small
\setlength{\tabcolsep}{4pt}
\begin{tabular}{@{}l c ccc@{}}
\toprule
& \textbf{\S102} & \multicolumn{3}{c}{\textbf{\S103}} \\
\cmidrule(lr){2-2}\cmidrule(lr){3-5}
\textbf{Method} & Overall & Overall & Primary & Secondary \\
\midrule
\multicolumn{5}{@{}l}{\textit{DesignCLIP}} \\
Image (mean$\to$sim) & 18.02 & 16.12 & 18.83 & 13.99 \\
Image-Patch MaxSim   & 22.21 & 19.08 & 25.04 & 14.62 \\
Text-Token MaxSim    & 20.88 & 19.86 & 20.71 & 18.80 \\
\textbf{DALI}        & \textbf{30.82} & \textbf{26.92} & \textbf{27.92} & \textbf{25.28} \\
\midrule
\multicolumn{5}{@{}l}{\textit{PatentCLIP}} \\
Image (mean$\to$sim) & 14.08 & 11.40 & 14.74 &  9.01 \\
Image-Patch MaxSim   & 20.38 & 16.12 & 20.45 & 13.63 \\
Text-Token MaxSim    & 21.73 & 19.93 & 20.99 & 18.73 \\
\textbf{DALI}        & \textbf{31.46} & \textbf{26.42} & \textbf{29.98} & \textbf{22.89} \\
\midrule
\multicolumn{5}{@{}l}{\textit{LAION CLIP}} \\
Image (mean$\to$sim) & 13.44 & 11.93 & 16.71 &  8.23 \\
Image-Patch MaxSim   & 24.87 & 18.22 & 22.77 & 14.39 \\
Text-Token MaxSim    & 17.81 & 14.32 & 15.71 & 13.43 \\
\textbf{DALI}        & \textbf{32.20} & \textbf{25.10} & \textbf{26.97} & \textbf{22.66} \\
\bottomrule
\end{tabular}
}
\caption{Comparison on ViT-B/32 encoders (mAP@10, \%). DesignCLIP and PatentCLIP are public encoders trained on design patent data; LAION CLIP is the general encoder.}
\label{tab:supp-encoders}
\end{table}

With Image-Patch MaxSim, the two patent-domain encoders reach 22.2/19.1 (DesignCLIP) and 20.4/16.1 (PatentCLIP) mAP@10 on \S102/\S103 Overall. DALI on the general CLIP ViT-B/32 reaches 32.2/25.1 and is above every baseline of the two patent-domain encoders in every column. Against their Image-Patch MaxSim, the gain is significant in seven of the eight comparisons (Table~\ref{tab:supp-encoders-tests}, top). Applying DALI to the two encoders themselves adds $+7.8$ to $+11.1$ on Overall over their own Image-Patch MaxSim, and the gain is significant in every cell except DesignCLIP on \S103 Primary (Table~\ref{tab:supp-encoders-tests}, bottom). The gain of DALI therefore holds on all three encoders.

\begin{table}[t]
\centering
{\small
\setlength{\tabcolsep}{3.5pt}
\begin{tabular}{@{}l r@{\,}l r@{}}
\toprule
\textbf{Cell} & $\Delta$\textbf{mAP} & \textbf{[95\% CI]} & $p$ \\
\midrule
\multicolumn{4}{@{}l}{\textit{DALI on LAION CLIP vs.\ Image-Patch MaxSim on DesignCLIP}} \\
\S102 Overall   & $+9.99$  & $[+2.86,+17.19]$ & $0.0073$ \\
\S103 Overall   & $+6.02$  & $[+2.12,+9.91]$  & $0.0025$ \\
\S103 Primary   & $+1.93$  & $[-3.08,+7.14]$  & $0.47$ \\
\S103 Secondary & $+8.04$  & $[+3.28,+12.92]$ & $0.0011$ \\
\multicolumn{4}{@{}l}{\textit{DALI on LAION CLIP vs.\ Image-Patch MaxSim on PatentCLIP}} \\
\S102 Overall   & $+11.82$ & $[+5.37,+18.74]$ & $0.0005$ \\
\S103 Overall   & $+8.98$  & $[+5.26,+12.77]$ & $<10^{-4}$ \\
\S103 Primary   & $+6.52$  & $[+1.80,+11.53]$ & $0.0095$ \\
\S103 Secondary & $+9.03$  & $[+4.64,+13.65]$ & $0.0001$ \\
\midrule
\multicolumn{4}{@{}l}{\textit{DALI vs.\ Image-Patch MaxSim, both on DesignCLIP}} \\
\S102 Overall   & $+8.61$  & $[+2.22,+15.25]$ & $0.0100$ \\
\S103 Overall   & $+7.84$  & $[+4.34,+11.42]$ & $<10^{-4}$ \\
\S103 Primary   & $+2.89$  & $[-2.03,+7.88]$  & $0.26$ \\
\S103 Secondary & $+10.66$ & $[+6.84,+14.63]$ & $<10^{-4}$ \\
\multicolumn{4}{@{}l}{\textit{DALI vs.\ Image-Patch MaxSim, both on PatentCLIP}} \\
\S102 Overall   & $+11.07$ & $[+5.31,+17.22]$ & $0.0002$ \\
\S103 Overall   & $+10.31$ & $[+7.01,+13.74]$ & $<10^{-4}$ \\
\S103 Primary   & $+9.53$  & $[+4.85,+14.41]$ & $0.0001$ \\
\S103 Secondary & $+9.26$  & $[+5.70,+13.05]$ & $<10^{-4}$ \\
\bottomrule
\end{tabular}
}
\caption{Paired per-query tests for Table~\ref{tab:supp-encoders} (AP@10).}
\label{tab:supp-encoders-tests}
\end{table}

\section{Fusion Controls and Weight Sensitivity}
\label{app:fusion}

To separate the effect of fusion from the effect of the granularity of the fused channels, we apply the fusion of DALI (per-query z-score, 1:1 weights) to coarser channel combinations. Text-Level + Image-Patch replaces only the text channel with whole-attribute matching, Text-Token + Image-Level replaces only the image channel with whole-drawing matching, and Text-Level + Image-Level replaces both channels with whole-unit matching. Table~\ref{tab:supp-fusion} compares them with DALI in eight cells.

\begin{table*}[t]
\centering
{\small
\setlength{\tabcolsep}{4pt}
\begin{tabular}{@{}l c cc cc cc@{}}
\toprule
& & \multicolumn{2}{c}{\textbf{Text-Level + Image-Patch}} & \multicolumn{2}{c}{\textbf{Text-Token + Image-Level}} & \multicolumn{2}{c}{\textbf{Text-Level + Image-Level}} \\
\cmidrule(lr){3-4}\cmidrule(lr){5-6}\cmidrule(lr){7-8}
\textbf{Cell} & \textbf{DALI} & mAP@10 & $\Delta$ ($p$) & mAP@10 & $\Delta$ ($p$) & mAP@10 & $\Delta$ ($p$) \\
\midrule
\multicolumn{8}{@{}l}{\textit{ViT-L/14}} \\
\S102 Overall   & 32.22 & 31.38 & $+0.84$ (0.53) & 28.95 & $+3.27$ (0.15) & 30.18 & $+2.04$ (0.35) \\
\S103 Overall   & 28.83 & 26.77 & $+2.06$ (0.082) & 24.89 & $+3.95$ (0.0062) & 23.95 & $+4.89$ (0.0021) \\
\S103 Primary   & 31.02 & 30.71 & $+0.32$ (0.82) & 26.72 & $+4.30$ (0.017) & 27.79 & $+3.23$ (0.11) \\
\S103 Secondary & 24.53 & 22.13 & $+2.40$ (0.093) & 22.71 & $+1.82$ (0.27) & 19.71 & $+4.82$ (0.0094) \\
\midrule
\multicolumn{8}{@{}l}{\textit{ViT-g/14}} \\
\S102 Overall   & 37.09 & 34.77 & $+2.32$ (0.067) & 31.54 & $+5.55$ (0.041) & 32.46 & $+4.64$ (0.020) \\
\S103 Overall   & 29.54 & 30.18 & $-0.63$ (0.56) & 24.97 & $+4.57$ ($<10^{-4}$) & 25.02 & $+4.52$ (0.0006) \\
\S103 Primary   & 33.01 & 34.18 & $-1.18$ (0.39) & 28.22 & $+4.78$ (0.0086) & 28.75 & $+4.25$ (0.013) \\
\S103 Secondary & 25.40 & 25.17 & $+0.23$ (0.85) & 21.38 & $+4.02$ (0.0015) & 20.74 & $+4.66$ (0.0060) \\
\bottomrule
\end{tabular}
}
\caption{Fusion controls (mAP@10, \%). Every combination uses the fusion of DALI. $\Delta$ is DALI minus the combination, and $p$ is from a paired per-query permutation test.}
\label{tab:supp-fusion}
\end{table*}

Text-Level + Image-Level is 2.0 to 4.9 points below DALI, and the difference is significant in six of the eight cells. Text-Token + Image-Level, which coarsens only the image channel, is 1.8 to 5.6 points below DALI, also significant in six of the eight cells. Text-Level + Image-Patch does not differ significantly from DALI in any cell (smallest $p=0.067$); DALI is higher in six cells and the control in two. These results support fusion of the two modalities and patch-level image matching as the sources of DALI's gain. The additional gain from matching text at the token level is not statistically confirmed.

\paragraph{Fusion weight.}
We also vary the fusion weight. The score is $(1-w)\,\tilde{S}_{\mathrm{tok}} + w\,\tilde{S}_{\mathrm{patch}}$, and the image weight $w$ is varied from 0 to 1 in steps of 0.1 (Table~\ref{tab:supp-weight}). The setting used throughout, $w=0.5$, is the best in five of the eight cells. In the other three cells the best value is 0.6 or 0.4 and exceeds $w=0.5$ by at most 0.8 points. The two extremes, $w=0$ and $w=1$, are the single-channel methods Text-Token MaxSim and Image-Patch MaxSim.

\begin{table*}[t]
\centering
{\small
\setlength{\tabcolsep}{5pt}
\begin{tabular}{@{}l ccccccc c@{}}
\toprule
\textbf{Cell} & $w{=}0.2$ & $0.3$ & $0.4$ & $0.5$ & $0.6$ & $0.7$ & $0.8$ & \textbf{Best} \\
\midrule
\multicolumn{9}{@{}l}{\textit{ViT-L/14}} \\
\S102 Overall   & 25.90 & 30.18 & 31.00 & \textbf{32.22} & 31.62 & 31.58 & 29.63 & 0.5 \\
\S103 Overall   & 24.32 & 26.55 & 28.18 & \textbf{28.83} & 28.18 & 27.38 & 25.96 & 0.5 \\
\S103 Primary   & 25.90 & 27.51 & 29.04 & 31.02 & \textbf{31.34} & 30.54 & 30.00 & 0.6 \\
\S103 Secondary & 22.39 & 24.33 & \textbf{25.29} & 24.53 & 23.77 & 23.17 & 21.57 & 0.4 \\
\midrule
\multicolumn{9}{@{}l}{\textit{ViT-g/14}} \\
\S102 Overall   & 28.07 & 33.48 & 35.61 & \textbf{37.09} & 36.50 & 35.73 & 35.29 & 0.5 \\
\S103 Overall   & 24.41 & 26.86 & 29.09 & \textbf{29.54} & 28.56 & 27.51 & 26.80 & 0.5 \\
\S103 Primary   & 26.09 & 27.79 & 31.30 & \textbf{33.01} & 32.58 & 31.35 & 31.67 & 0.5 \\
\S103 Secondary & 22.67 & 24.70 & \textbf{25.52} & 25.40 & 24.45 & 23.63 & 22.01 & 0.4 \\
\bottomrule
\end{tabular}
}
\caption{Fusion weight sweep (mAP@10, \%). $w$ is the weight of the Image-Patch channel; $w=0.5$ is the setting used in the main text.}
\label{tab:supp-weight}
\end{table*}

\section{Candidate-Pool Robustness}
\label{app:pool}

We test whether the conclusions depend on the size or composition of the candidate pool with four alternative pools. Every variant keeps all cited references and the same time filter.

\begin{itemize}
\item \emph{Resampled}: the sampling rule of the original pool (patents granted in 2007--2020, at most 20 per Locarno top-level class and grant year) with a new seed, excluding every existing candidate and every cited reference. It yields 7,966 new distractors.
\item \emph{2$\times$}: the original and the resampled distractors together, 16,099 in total.
\item \emph{Same-class}: only candidates in the query's U.S. design class, with a median of 268 (\S102) and 283 (\S103) candidates per query.
\item \emph{Class-proportional}: 2,651 distractors drawn in proportion to the class-by-year distribution of DeepPatent2, averaged over five draws.
\end{itemize}

\begin{table*}[t]
\centering
{\small
\setlength{\tabcolsep}{5pt}
\begin{tabular}{@{}l rr rr rr rr@{}}
\toprule
& \multicolumn{2}{c}{\textbf{\S102 Overall}} & \multicolumn{2}{c}{\textbf{\S103 Overall}} & \multicolumn{2}{c}{\textbf{\S103 Primary}} & \multicolumn{2}{c}{\textbf{\S103 Secondary}} \\
\cmidrule(lr){2-3}\cmidrule(lr){4-5}\cmidrule(lr){6-7}\cmidrule(lr){8-9}
\textbf{Pool} & DALI & $\Delta$ & DALI & $\Delta$ & DALI & $\Delta$ & DALI & $\Delta$ \\
\midrule
\multicolumn{9}{@{}l}{\textit{ViT-L/14}} \\
Original           & 32.22 & $+7.78^{*}$ & 28.83 & $+7.67^{*}$ & 31.02 & $+4.77^{*}$ & 24.53 & $+7.77^{*}$ \\
Resampled          & 32.00 & $+7.64^{*}$ & 28.52 & $+7.09^{*}$ & 30.44 & $+3.23$     & 24.68 & $+8.27^{*}$ \\
2$\times$          & 28.79 & $+7.20^{*}$ & 25.59 & $+6.83^{*}$ & 28.26 & $+3.97$     & 21.72 & $+7.33^{*}$ \\
Same-class         & 46.56 & $+8.66^{*}$ & 41.82 & $+6.36^{*}$ & 44.94 & $+3.58$     & 34.31 & $+7.06^{*}$ \\
Class-proportional & 36.97 & $+9.23^{*}$ & 32.70 & $+8.36^{*}$ & 34.32 & $+4.98^{*}$ & 28.16 & $+8.92^{*}$ \\
\midrule
\multicolumn{9}{@{}l}{\textit{ViT-g/14}} \\
Original           & 37.09 & $+8.73^{*}$ & 29.54 & $+5.65^{*}$ & 33.01 & $+3.05$     & 25.40 & $+6.73^{*}$ \\
Resampled          & 36.41 & $+6.63^{*}$ & 29.53 & $+5.61^{*}$ & 32.85 & $+3.05$     & 26.15 & $+6.73^{*}$ \\
2$\times$          & 32.81 & $+6.13^{*}$ & 25.86 & $+5.22^{*}$ & 29.99 & $+2.84$     & 22.55 & $+6.42^{*}$ \\
Same-class         & 49.60 & $+5.49^{*}$ & 45.11 & $+4.00^{*}$ & 47.66 & $+1.50$     & 37.71 & $+4.78^{*}$ \\
Class-proportional & 41.64 & $+7.85^{*}$ & 33.99 & $+5.94^{*}$ & 36.85 & $+3.59$     & 29.44 & $+6.77^{*}$ \\
\bottomrule
\end{tabular}
}
\caption{Retrieval results under alternative candidate pools (mAP@10, \%). $\Delta$ is the gain of DALI over Image-Patch MaxSim; $^{*}$ marks $p<0.05$ in a paired per-query permutation test.}
\label{tab:supp-pool}
\end{table*}

In Table~\ref{tab:supp-pool}, DALI ranks first among the methods of the main results table in all 32 cells of the four variants. Its gain over Image-Patch MaxSim is significant in every Overall and Secondary cell ($p\le 0.027$), between $+4.0$ and $+9.2$ mAP@10. On Primary the gain is positive in every cell ($+1.5$ to $+5.0$) but mostly not significant, the same pattern as with the original pool. Absolute scores are not comparable across pools: the Same-class pool has far fewer candidates and therefore higher scores, and the doubled pool has lower scores.

\paragraph{Pool size.}
We further draw random subsets of the doubled pool with 1,017, 2,033, 4,066, 8,133, and 12,200 distractors, five draws per size, and compare them with the full 16,099. DALI ranks first among the methods of the main results table at every size in all eight cells and in every draw, and its margin over the runner-up is at least $+2.6$ mAP@10.

\section{Incomplete-Label Analysis}
\label{app:incomplete}

Examiner citations are not an exhaustive list of the relevant prior art, so an uncited candidate that a method ranks high is not necessarily irrelevant. To estimate how much this affects the comparison, an LLM judged the uncited candidates in the top 10 of DALI and of Image-Patch MaxSim (ViT-g/14): 5,234 query--candidate pairs, 1,633 for \S102 and 3,601 for \S103.

\paragraph{Judging setup.}
The judge is GPT-6.1 Sol with medium reasoning effort and a fixed JSON output schema, and it receives one pair per request. It sees only drawings, namely the crops that the retrievers encode, at most ten per patent, without patent numbers, titles, classes, or text. It is blind to the retrieval method, the rank, and the citation status: these were joined to the judgments only after every pair had been judged, and the model, the prompt, and the settings were frozen before the run. Each pair receives one of three grades. \emph{Citable}: under \S102, an ordinary observer would regard the overall appearance of the two designs as substantially the same; under \S103, the candidate has basically the same design characteristics as the query (Primary) or clearly shows a prominent ornamental feature of the query (Secondary). \emph{Related}: the same type of article with some shared features, but too different to support a citation. \emph{Unrelated}: a different article or a clearly different appearance. The strict criterion counts citable pairs only, and the broad criterion counts citable and related pairs.

\paragraph{Calibration.}
To calibrate the two criteria, the 483 examiner-cited pairs were mixed with the uncited pairs and judged in the same way, so the judge could not tell them apart. Table~\ref{tab:supp-judge-calib} reports the share of them that passes each criterion. The broad criterion accepts 89.2\% of the examiner-cited pairs and the strict criterion 40.4\%.

\begin{table}[t]
\centering
{\small
\setlength{\tabcolsep}{5pt}
\begin{tabular}{@{}l r cc@{}}
\toprule
\textbf{Cited role} & $n$ & \textbf{Broad} & \textbf{Strict} \\
\midrule
\S102                 & 124 & 86.3  & 28.2 \\
\S103 Primary         & 140 & 92.1  & 55.0 \\
\S103 Secondary       & 212 & 88.7  & 37.3 \\
\S103 both roles      & 7   & 100.0 & 57.1 \\
\midrule
All                   & 483 & 89.2  & 40.4 \\
\bottomrule
\end{tabular}
}
\caption{Share of the examiner-cited pairs that passes each criterion of the LLM judge (\%).}
\label{tab:supp-judge-calib}
\end{table}

\paragraph{Results.}
Under the strict criterion, 152 of the 5,234 uncited pairs (2.9\%) are rated citable. Because only 40.4\% of the examiner-cited pairs pass this criterion, we read this count as a lower bound. The broad criterion flags 1,906 uncited pairs as candidates for expert review. These candidates are more frequent in the results of DALI than in those of Image-Patch MaxSim (47.4\% vs.\ 33.2\% of the uncited top 10).

\begin{table}[t]
\centering
{\small
\setlength{\tabcolsep}{2.5pt}
\begin{tabular}{@{}l cc@{}}
\toprule
\textbf{Method} & \textbf{\S102} & \textbf{\S103} \\
\midrule
\multicolumn{3}{@{}l}{\textit{mAP@10}} \\
DALI               & 37.09 / 37.47 / 52.75 & 29.54 / 33.32 / 60.29 \\
Image-Patch MaxSim & 28.36 / 28.94 / 28.79 & 23.89 / 26.87 / 41.66 \\
\midrule
\multicolumn{3}{@{}l}{\textit{Recall@10}} \\
DALI               & 51.85 / 52.23 / 67.19 & 41.38 / 48.80 / 67.57 \\
Image-Patch MaxSim & 37.35 / 37.80 / 44.63 & 36.61 / 40.38 / 49.76 \\
\bottomrule
\end{tabular}
}
\caption{Re-scoring with judged candidates added as positives (\%, ViT-g/14, Overall): examiner citations only / plus strict-criterion pairs / plus broad-criterion pairs.}
\label{tab:supp-judge}
\end{table}

Table~\ref{tab:supp-judge} re-scores both methods after adding either set to the ground truth. In both cases DALI stays above Image-Patch MaxSim, and the gap in mAP@10 is significant in a paired per-query permutation test with 10{,}000 resamples ($p\le 0.0007$).

\paragraph{Limitations.}
An LLM judgment is not an expert judgment, and the precision of the broad set was not measured, so the broad re-scoring is an upper-side assumption rather than an estimate. The judge sees at most ten crops per patent, as the retrievers do, and the model does not accept a temperature setting, so judging the pairs again can change some grades. The 1,906 pairs will be released as candidates for expert review.

\section{Efficiency}
\label{app:efficiency}

Table~\ref{tab:supp-efficiency} reports the index size and the query latency of DALI in the setting of the main results. The index holds every patent a split scores (the 8,133 distractors and the cited references): on average about 1,660 patch embeddings and 660 text-token embeddings per patent. Patch embeddings are stored and scored in 16-bit floating point and text-token embeddings in 32-bit floating point, as in the reported runs.

\begin{table}[t]
\centering
{\small
\setlength{\tabcolsep}{3.5pt}
\begin{tabular}{@{}l cc cc@{}}
\toprule
& \multicolumn{2}{c}{\textbf{\S102}} & \multicolumn{2}{c}{\textbf{\S103}} \\
\cmidrule(lr){2-3}\cmidrule(lr){4-5}
& ViT-L & ViT-g & ViT-L & ViT-g \\
\midrule
Index per patent (MB) & 4.6  & 6.1  & 4.6  & 6.1 \\
Index in total (GB)   & 38.0 & 50.6 & 39.3 & 52.4 \\
Latency, mean (s)     & 1.20 & 1.45 & 1.26 & 1.52 \\
Latency, 95th pct.\ (s) & 1.62 & 1.96 & 1.72 & 2.08 \\
\bottomrule
\end{tabular}
}
\caption{Index size and per-query latency of DALI on one NVIDIA RTX 3090.}
\label{tab:supp-efficiency}
\end{table}

\paragraph{Measurement.}
Latency is the time of an exhaustive search for one query: MaxSim over every candidate in each channel, per-query z-score, and the 1:1 sum. Every query of a split is timed with its own vector counts. Because the index is larger than the 24\,GB of GPU memory, it is held on the GPU in parts, and the time of a query is the sum over the parts; moving the parts to the GPU is not included.

\paragraph{Scaling.}
New patents are indexed once offline, without retraining. The z-score, however, uses the mean and standard deviation over all time-valid candidates, so every candidate must be scored for every query, and the per-query cost grows with the number of candidates.

\section{Indexing Token Counts and Cost}
\label{app:cost}

\begin{table}[t]
\centering
{\small
\setlength{\tabcolsep}{4pt}
\begin{tabular}{@{}l l rrr@{}}
\toprule
\textbf{Extractor} & \textbf{Split} & \textbf{Input} & \textbf{Output} &
\textbf{USD} \\
\midrule
Claude Sonnet 4.6     & \S102 & 63.90M & 7.01M & 148.45 \\
                      & \S103 & 66.28M & 7.35M & 154.51 \\
GPT-4.1               & \S102 & 53.09M & 1.74M & 60.06 \\
                      & \S103 & 55.03M & 1.84M & 62.40 \\
Gemini 2.5 Pro        & \S102 & 17.79M & 1.85M & 20.39 \\
                      & \S103 & 18.72M & 1.99M & 21.63 \\
\bottomrule
\end{tabular}
}
\caption{Indexing usage per extractor and split (M = million tokens).}
\label{tab:supp-cost}
\end{table}

Indexing issues one extraction call per patent. Table~\ref{tab:supp-cost} reports the tokens and batch-API cost of each run. Qwen3.5-35B-A3B is omitted: it runs locally from open weights at no API cost.

Two analyses in this appendix incurred further API cost. Extracting design attributes for the 7,966 patents of the resampled pool (Appendix~\ref{app:pool}) with Claude Sonnet 4.6 cost 142.44 USD, and the LLM judging of Appendix~\ref{app:incomplete} cost 182.35 USD.

\section{Randomness and Seeding}
\label{app:seeds}

In the main experiments randomness enters in two places. The two lower-bound baselines,
\emph{Random (uniform)} and \emph{Random (same-class)}, are each averaged over 100 trials drawn from a NumPy \texttt{Generator} seeded with 42 for ReD-OA-102 and 145 for ReD-OA-103. The analysis of Appendix~\ref{app:significance} seeds
its resampling with 42.

Per trial, \emph{Random (uniform)} draws $\min(50,\,|C_t(q)|)$ candidates without replacement from the query's time-valid candidates $C_t(q)$, a uniformly random ranking truncated at the deepest cutoff we report.
\emph{Random (same-class)} draws first from the time-valid candidates sharing the query's U.S.\ national design class and then from the remainder, filling the same 50 positions.

The robustness analyses of Appendix~\ref{app:pool} add sampling of candidate pools. The resampled pool is drawn once with seed 43, and each pool-size subset and the class-proportional pool are averaged over five draws.

Every other method, including DALI, is deterministic. None involves training, sampling, or dropout: attribute texts are extracted once and cached, and CLIP encoders run in inference mode. We report a single run for each.

\section{Computing Infrastructure}
\label{app:infra}

All experiments run on a single workstation with one NVIDIA GeForce RTX 3090 (24\,GB), an Intel Core i9-11900, and 128\,GB of system memory, running Ubuntu 22.04.5 (kernel 6.8.0) with NVIDIA driver 535.309.01 and CUDA 12.1. The software environment is Python 3.11.15, PyTorch 2.4.1, cuDNN 9.1.0, \texttt{open\_clip\_torch} 3.3.0, and NumPy 2.4.3.

\ifsuppStandalone
\bibliography{aaai2027}
\end{document}
\fi

\end{document}